\documentclass[
    aps,
    pra,
    twocolumn,
    10pt,
    floatfix
]{revtex4-2}

\usepackage{minitoc}
\usepackage[toc,page,header]{appendix}
\usepackage{physics}
\usepackage{xfrac}
\usepackage{graphicx}
\usepackage{subfigure}
\usepackage{mathdots}
\usepackage{mathtools}
\usepackage{amsfonts,amssymb,amsmath}
\usepackage{bm}
\usepackage{mathrsfs}
\usepackage[]{graphics,graphicx,epsfig}
\usepackage{amsthm}
\usepackage{csquotes}
\MakeOuterQuote{"}
\usepackage{epstopdf}
\usepackage{tikz}
\usepackage{paralist}
\usepackage{diagbox}
\usepackage[inline]{enumitem}
\usepackage{qcircuit}
\usepackage{dsfont}
\usepackage{hyperref}
\usepackage{algorithm}
\usepackage{algpseudocode}
\usepackage{ninecolors}
\usepackage[normalem]{ulem}
\usepackage{tcolorbox}
\tcbuselibrary{breakable}

\def\identity{\leavevmode\hbox{\small1\kern-3.8pt\normalsize1}}

\newtheorem{theorem}{Theorem}

\newtheorem{lemma}{Lemma}

\newtheorem{corollary}{Corollary}
\theoremstyle{remark}

\newcommand{\bbF}{\mathbb{F}}

\newcommand{\caQ}{\mathcal{Q}}

\newcommand{\caS}{\mathcal{S}}

\newcommand{\rmi}{\mathrm{i}}

\newcommand{\sgn}{\mathrm{sgn}}

\def\eqref#1{\textup{(\ref{#1})}}

\newcommand{\thref}[1]{Theorem~\ref{#1}}

\newcommand{\sref}[1]{Sec.~\ref{#1}}

\newcommand{\sinc}{\mathrm{sinc}}
\def\<{\langle}
\def\>{\rangle}

\newcounter{myalgorithm}

\usepackage{hyperref}

\begin{document}

\preprint{APS/123-QED}

\title{Learning Structure and Parameters of Periodically Modulated Hamiltonians}

\author{Chunxia Li}
\affiliation{Department of Physics, Institute for Quantum Science and Technology, Shanghai University, Shanghai 200444, China}
\author{Yongping Zhang}
\email{yongping11@t.shu.edu.cn}
\affiliation{Department of Physics, Institute for Quantum Science and Technology, Shanghai University, Shanghai 200444, China}
\author{Changhao Yi}
\email{cyi@shu.edu.cn}
\affiliation{Department of Physics, Institute for Quantum Science and Technology, Shanghai University, Shanghai 200444, China}

\begin{abstract}
Accurate Hamiltonian learning is essential for characterizing quantum devices, validating quantum simulations, and advancing quantum sensing. Here, we develop a unified framework for learning periodically driven Hamiltonians, reconstructing their unknown Pauli terms, static coefficients, modulation amplitudes, and frequencies. Our protocol begins with short-time Bell sampling to identify the active Pauli terms. Hamiltonian reshaping then isolates individual terms, allowing Ramsey measurements to yield preliminary estimates of their coefficients. Using these estimates, we apply static-field compensation and signal attenuation to prepare the system for frequency estimation. Next, we integrate frequency-selective quantum sensing, quantum signal processing, and quantum search to pinpoint the unknown modulation frequencies. Given coherent oracle access and sufficient frequency discrimination, this strategy achieves a quadratic speedup in query complexity over sequential scanning, while frequency precision scales inversely with the interrogation time. Once the frequencies are determined, synchronized Ramsey measurements refine the static coefficients and modulation amplitudes by explicitly accounting for frequency estimation errors. We validate this reconstruction procedure through numerical simulations of single- and three-qubit systems and analyze how signal attenuation and frequency uncertainty impact coefficient precision and sensing overhead. Ultimately, our framework establishes a systematic methodology for characterizing periodically driven quantum systems and demonstrates the practical advantage of quantum-enhanced frequency search.
\end{abstract}

\maketitle

\section{Introduction}

Hamiltonian learning aims to reconstruct quantum interactions from experimental observations, such as dynamical evolution and measurement outcomes~\cite{Granade2012,Wiebe2014}, playing a central role in quantum-device characterization, quantum-simulation verification, and many-body physics~\cite{Hangleiter2024,Carrasco2021,Anshu2021,Zhao2021}. Existing methods typically infer Hamiltonian parameters from stationary states or dynamical measurements~\cite{Bairey2019,Anshu2021,Haah2024,Zhang2014,Li2020}, with recent advances achieving Heisenberg-limited precision~\cite{Huang2023Heisenberg,Dutkiewicz2023,Ma2024,Hu2025,shin2026heisenberg} and enabling structure-agnostic reconstruction~\cite{Bakshi2024Structure,Hu2025AnsatzFree}.

However, most established frameworks assume static Hamiltonians, whereas realistic quantum platforms frequently feature periodic driving and time-dependent interactions~\cite{Goldman2014}. Learning such systems requires identifying both the underlying interaction structure and its time-dependent coefficients~\cite{li26floquet,JimenezRodriguez2026}. This introduces two primary challenges: oscillating coefficients can average out over fixed observation windows while unknown modulation frequencies create an additional parameter-estimation bottleneck. Meanwhile, recent progress in algorithmic quantum sensing has shown that quantum subroutines can substantially enhance metrological performance~\cite{Allen2025,Kannan2026AlgorithmicQuantumSensing,colter2026sensing}, motivating us to adapt these techniques to learn periodically modulated Hamiltonians.

In this work, we develop a unified framework for learning periodically modulated Pauli Hamiltonians without prior knowledge of their interaction structure. We first recover the unknown Pauli support via short-time Bell sampling over randomized observation windows, which mitigates temporal cancellation assuming phase-synchronized access to the external drive. Once the support is identified, time-dependent Hamiltonian reshaping isolates individual Pauli terms for subsequent parameter estimation.

For each isolated term, Ramsey measurements~\cite{Ramsey1950,Degen2017,Beaudoin2018,Chowdhury2023} yield preliminary estimates of the static coefficient and modulation amplitude. These estimates inform static-field compensation and signal attenuation prior to frequency identification. We then construct frequency-selective sensing operations and apply quantum signal processing (QSP)~\cite{Allen2025,Martyn2021QSP} to flag resonant candidates. Combining this QSP-based oracle with the Boyer--Brassard--H{\o}yer--Tapp (BBHT) algorithm~\cite{Boyer1998} enables coherent frequency search without testing every candidate sequentially.

For $K$ candidate frequencies, sequential scanning requires $O(K)$ tests, whereas QSP--BBHT reduces the expected number of coherent oracle queries to $\widetilde{O}(\sqrt{K})$ under suitable frequency-discrimination conditions (throughout this paper, $\widetilde{O}$ denotes asymptotic upper bounds with logarithmic factors suppressed). Importantly, this quadratic speedup applies strictly to oracle query complexity rather than total physical resources, which must also account for Hamiltonian reshaping and coherent control. Moreover, because direct time-domain fitting and adaptive Ramsey estimation do not rely on discrete candidate scanning, our bound does not imply an unconditional advantage over those strategies; Table~\ref{tab:frequency-comparison} summarizes these trade-offs.

Following frequency identification, synchronized Ramsey measurements refine the static coefficients and modulation amplitudes while explicitly accounting for residual frequency uncertainty. Although sufficiently accurate frequency estimates allow inverse-time scaling during coefficient refinement, the cumulative sensing overhead may prevent the end-to-end protocol from maintaining Heisenberg scaling in total evolution time.

Overall, rather than merely applying quantum search to signal spectroscopy as in prior algorithmic sensing protocols~\cite{Allen2025,Liu2026}, our framework embeds coherent frequency search within an end-to-end protocol for periodically modulated many-body Hamiltonians. Our primary contributions lie in five interconnected advances: (1)~support-agnostic learning of time-dependent Pauli Hamiltonians despite temporal cancellation; (2)~hierarchical identification with imperfect parameter compensation across sequential estimation stages; (3)~constructing a coherent frequency-search channel from randomized many-body Hamiltonian reshaping; (4)~integrating approximate amplitude estimation, static-field compensation, and signal attenuation prior to frequency search; and (5)~rigorously propagating frequency uncertainty into subsequent coefficient refinement. We establish guarantees across every stage of this pipeline, analyze the impact of approximate control and frequency uncertainty, and validate our reconstruction procedure through numerical simulations of single- and three-qubit Hamiltonians under idealized controls to illustrate key precision--resource trade-offs.

The remainder of this paper is organized as follows. Section~\ref{sec:learning_task} formulates the learning problem, Sec.~\ref{sec:time_dependent_structure} develops the structure-learning protocol, and Sec.~\ref{sec:learning-procedure} details parameter estimation and coherent frequency search. Section~\ref{sec:numerical} presents numerical demonstrations, and Sec.~\ref{sec:conclusion} concludes. Technical proofs are deferred to the appendices.

\begin{table*}[t]
\caption{
Comparison of frequency-estimation strategies.
Here $K$ denotes the number of candidate frequencies.
The first two methods use a common discrimination oracle;
the complexities do not include physical control overhead.}
\label{tab:frequency-comparison}
\begin{ruledtabular}
\begin{tabular}{lll}
Method & Strategy & Query complexity \\
\hline
Sequential scanning
& Individual candidate testing
& $O(K)$ \\
QSP--BBHT search
& Coherent frequency search
& $\widetilde O(\sqrt K)$ \\
Ramsey estimation
& Direct time-domain signal fitting
& Not characterized by $K$ \\
\end{tabular}
\end{ruledtabular}
\end{table*}

\begin{figure*}[t]
\centering
\includegraphics[width=0.90\textwidth]{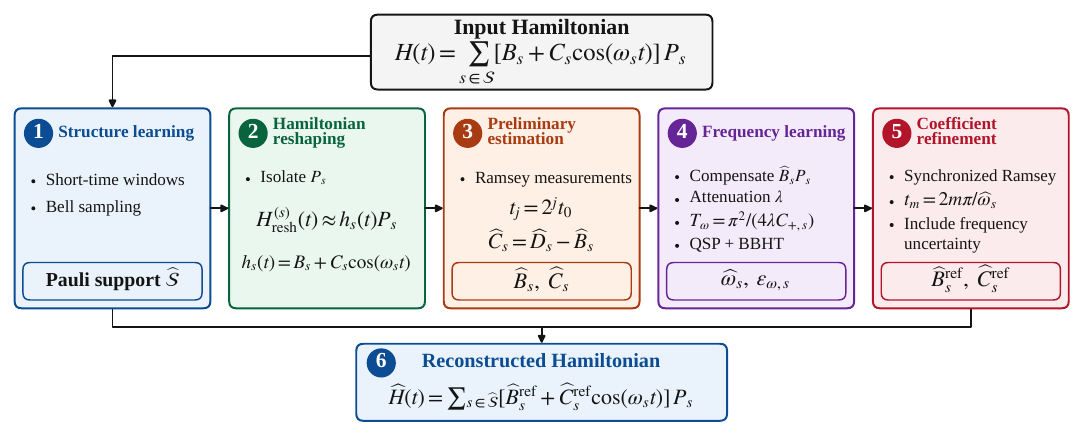}
\caption{Schematic workflow for learning a periodically time-dependent Hamiltonian.}
\label{fig:method_pipeline}
\end{figure*}

\section{The periodic Hamiltonian learning task}
\label{sec:learning_task}

We consider an unknown Hamiltonian acting on $n$ qubits with periodically modulated Pauli coefficients,
\begin{equation}
H(t)
=
\sum_{s\in\mathcal S}
\left[
B_s+C_s\cos(\omega_s t)
\right]P_s,
\label{eq:periodic-hamiltonian}
\end{equation}
where $P_s\in\{I,X,Y,Z\}^{\otimes n}$ denotes an $n$-qubit Pauli string, $B_s\in\mathbb R$ is its static coefficient, $C_s\in\mathbb R$ is its modulation amplitude, and $\omega_s>0$ is its angular frequency whenever $C_s\neq 0$. We index the Pauli strings by binary vectors $s\in\mathbb F_2^{2n}$, where $\mathbb F_2=\{0,1\}$ is the binary field and $s=0$ corresponds to the identity operator. The unknown support $\mathcal S\subseteq\mathbb F_2^{2n}\setminus\{0\}$ comprises all nonidentity Pauli strings for which at least one of $B_s$ or $C_s$ is nonzero. Because these strings need not be geometrically local, this model encompasses periodically driven systems with arbitrary many-body interactions~\cite{Hu2025AnsatzFree,Bukov2015}.

Our objective is to reconstruct $H(t)$ by identifying its support $\mathcal S$ and estimating the corresponding parameters $B_s$, $C_s$, and $\omega_s$ to prescribed target accuracies. We assume known bounds on the coefficients and nonzero modulation frequencies; in particular, the frequencies satisfy
\begin{equation}
0<\omega_{\min}\le\omega_s\le\omega_{\max}
\qquad \forall\, C_s\neq 0.
\end{equation}
Because a frequency is undefined when $C_s=0$, frequency estimation is performed only for modulated terms.

To reliably distinguish modulated terms from purely static ones, we assume a known amplitude gap $C_{\min}>0$ such that every supported term satisfies
\begin{equation}
C_s=0
\quad\text{or}\quad
|C_s|\ge C_{\min}.
\end{equation}
During preliminary parameter estimation, we obtain an estimate $\widehat C_s$ with additive error at most $\epsilon_C < C_{\min}/4$, allowing a term to be classified as modulated whenever $|\widehat C_s|\ge C_{\min}/2$. Beyond enabling finite-precision classification, this amplitude gap supplies the lower bound on $|C_s|$ needed to calibrate the frequency search.

For preliminary parameter estimation, we further assume that the modulation amplitudes and frequencies satisfy
\begin{equation}
    |C_s| \le C_{\max}\quad \forall\, s,\qquad \frac{C_{\max}}{\omega_{\min}}<\frac{\pi}{6}.
    \label{eq:weak-modulation-condition}
\end{equation}
This weak-modulation condition ensures that the oscillatory contribution to the accumulated Ramsey phase remains sufficiently small to permit unambiguous multiscale phase unwrapping.

We assume black-box access to the time-dependent evolution operator
\begin{equation}
U(t_2,t_1)
=
\mathcal T\exp\left[
-\rmi\int_{t_1}^{t_2}H(u)\,du
\right],
\end{equation}
where $\mathcal T$ denotes time ordering and $t_2\ge t_1$, together with the ability to prepare input states, apply controlled Pauli operations, and perform projective measurements. We quantify protocol cost using three primary metrics: the total number of experimental runs, the aggregate Hamiltonian evolution time, and the total count of quantum control operations.

An essential requirement of our framework is phase-synchronized access to the external drive. Specifically, each experimental run can be initialized relative to a common reference phase, so that repeated runs experience identical time dependence. Interrogation windows can also begin at prescribed time offsets relative to this reference, which is necessary for our randomized structure-learning procedure.

For coherent frequency search, we additionally assume that the external drive can be reinitialized to the reference phase while the quantum register is held in a coherent quantum memory. Restarting the drive neither resets nor measures the register, preserving quantum coherence across queries to different candidate frequencies. This capability enables coherent oracle access to the same elementary sensing unit (ESU), as required by QSP and amplitude amplification. Within any uninterrupted interrogation window, however, the drive evolves continuously according to Eq.~\eqref{eq:periodic-hamiltonian} and cannot be independently reset. Note that the time and control overhead of drive reinitialization and coherent quantum storage are excluded from the Hamiltonian sensing-time complexity and must be accounted for separately in a physical implementation.

Under these assumptions, we structure the learning protocol into two sequential stages. First, we recover the unknown Pauli support $\mathcal S$ via short-time Bell sampling. Second, once the support is known, time-dependent Hamiltonian reshaping isolates each Pauli term so that its static coefficient, modulation amplitude, and modulation frequency can be estimated individually. Figure~\ref{fig:method_pipeline} illustrates the complete workflow.

\section{Time-dependent structure learning}
\label{sec:time_dependent_structure}

We begin by identifying the Pauli operators that appear in Eq.~\eqref{eq:periodic-hamiltonian}. In a time-independent Hamiltonian, short-time Bell sampling reveals nonzero Pauli terms through their direct contributions to the evolution operator. Under periodic driving, however, an oscillating coefficient can change sign and nearly cancel over an observation window, obscuring a supported term. To prevent such temporal cancellation, we extend hierarchical structure learning by randomizing the initial times of the Bell-sampling experiments. The complete procedure is given in Algorithm~\ref{alg:hierarchical-structure}.

\begin{figure}[t]

\refstepcounter{myalgorithm}
\label{alg:hierarchical-structure}

\noindent
\textbf{ALGORITHM \themyalgorithm.}\quad
Hierarchical structure learning.

\vspace{4pt}

\begin{tcolorbox}[
    colback=blue!3,
    colframe=blue!35,
    boxrule=0.5pt,
    arc=1mm,
    left=5pt,
    right=5pt,
    top=5pt,
    bottom=5pt,
    width=\linewidth,
    before skip=0pt,
    after skip=0pt,
    fontupper=\footnotesize
]

\setlength{\parindent}{0pt}
\setlength{\parskip}{2pt}
\setlength{\abovedisplayskip}{3pt}
\setlength{\belowdisplayskip}{3pt}
\setlength{\abovedisplayshortskip}{2pt}
\setlength{\belowdisplayshortskip}{2pt}
\raggedright

\textbf{Input:}
Black-box access to $U(t_2,t_1)$;
known bounds $a_{\min}$, $a_{\max}$, $m_{\max}$,
$\omega_{\min}$, $\omega_{\max}$, and $C_{\min}$;
and failure probability $\delta$.
Here $|\mathcal S|\le m_{\max}$ and
\[
a_{\min}\le\max\{|B_s|,|C_s|\}\le a_{\max},
\qquad s\in\mathcal S.
\]

\textbf{Output:}
Estimated Pauli support $\widehat{\mathcal S}$
or a failure flag.

\textbf{Procedure:}

\begin{enumerate}[
    leftmargin=1.6em,
    label=\arabic*.,
    itemsep=3pt,
    topsep=2pt,
    parsep=0pt
]

\item
\textbf{Initialization.}
Set $\mathcal S_0=\varnothing$ and
$\widehat H_{\rm dom}^{(0)}(t)=0$.
Choose
\[
J=\left\lceil
\log_2\frac{a_{\max}}{a_{\min}}
\right\rceil,
\qquad
\delta_j=\frac{\delta}{2(J+1)}.
\]
Set $T_{\rm obs}\ge2\pi/\omega_{\min}$.

\item
\textbf{Detection scale.}
For $j=0,\ldots,J$, repeat Steps 3--5 with
\[
a_j=\max\{a_{\min},2^{-j}a_{\max}\},
\qquad
\mu_j=\frac{a_j}{4}.
\]
Choose $t_j,r_j,L_j,N_j$ according to the
conditions in
Appendix~\ref{proof:hierarchical-support-recovery},
with detection failure probability $\delta_j$.

\item
\textbf{Random-time Bell sampling.}
Draw independent initial times $\tau_{j,\ell}$
uniformly from $[0,T_{\rm obs}]$,
for $\ell=1,\ldots,L_j$.
For each window, implement the compensated evolution
$V_{\tau_{j,\ell},t_j,r_j}$ using
$\widehat H_{\rm dom}^{(j)}(t)$
and collect $N_j$ independent Bell samples.
Let $N_{j,\ell,s}$ denote the number of outcomes
with label $s$.

\item
\textbf{Support update.}
Identify new labels
\[
\begin{aligned}
\Delta\mathcal S_j
={}&
\bigcup_{\ell=1}^{L_j}
\Bigl\{
s\notin\mathcal S_j\cup\{0\}:
\frac{N_{j,\ell,s}}{N_j}
\ge
\frac{37}{256}\mu_j^2t_j^2
\Bigr\}.
\end{aligned}
\]
Update
$\mathcal S_{j+1}
=\mathcal S_j\cup\Delta\mathcal S_j$.

\item
\textbf{Dominant-term compensation.}
If $j<J$, estimate the parameters of the newly
identified terms and, if necessary, refine those
of previously identified terms.
Use support-independent Hamiltonian reshaping
for each target Pauli operator.

Update $\widehat H_{\rm dom}^{(j+1)}(t)$
on the support $\mathcal S_{j+1}$ with sufficient
parameter accuracy to satisfy the compensation-error
condition of the next stage, with failure probability
at most $\delta_{j+1}$.
If the parameter-estimation procedure returns
a failure flag, terminate and return failure.

\item
\textbf{Termination.}
After the final stage $j=J$, return
$\widehat{\mathcal S}=\mathcal S_{J+1}$.

\end{enumerate}
\end{tcolorbox}

\end{figure}

Suppose that a subset $\mathcal S_0\subseteq\mathcal S$ of the Pauli support has already been identified. We decompose the Hamiltonian as
\begin{equation}
H(t)=H_{\rm dom}(t)+H_{\rm res}(t),
\end{equation}
where $H_{\rm dom}(t)$ is supported on $\mathcal S_0$ and $H_{\rm res}(t)$ collects the remaining terms. Let $\widehat H_{\rm dom}(t)$ be an estimate of $H_{\rm dom}(t)$ supported on $\mathcal S_0$.

To suppress the dominant contribution, we partition an observation window $[\tau,\tau+t]$ into $r$ equal subintervals with endpoints $\tau_\ell=\tau+\ell t/r$ and apply the compensated propagator
\begin{equation}
V_{\tau,t,r}
=
\overleftarrow{\prod}*{\ell=0}^{r-1}
\left[
e^{\rmi\widehat H*{\rm dom}(\tau_\ell)t/r}
U(\tau_{\ell+1},\tau_\ell)
\right],
\label{eq:time_dependent_compensation}
\end{equation}
where later-time factors appear to the left. This sequence approximates the evolution generated by the effective residual Hamiltonian
\begin{equation}
\widetilde H_{\rm res}(t)
=
H(t)-\widehat H_{\rm dom}(t).
\end{equation}

For each unlearned term $s\in\mathcal S\setminus\mathcal S_0$, compensation preserves its window-averaged coefficient
\begin{equation}
\overline\mu_s(\tau,t)
=
\frac1t\int_\tau^{\tau+t}
[B_s+C_s\cos(\omega_s u)]\,du,
\end{equation}
which governs its leading-order Bell-sampling probability. Randomizing the initial time $\tau$ avoids persistent temporal cancellation, ensuring that each sufficiently strong term is detected with constant probability under suitable observation conditions.

Assume at most $m_{\max}$ terms remain unlearned and satisfy
\begin{equation}
\max{|B_s|,|C_s|}\ge a_{\min}>0,
\qquad s\in\mathcal S\setminus\mathcal S_0.
\end{equation}
Define the threshold parameter $\mu_{\rm th}=a_{\min}/4$ and the candidate set
\begin{equation}
\mathcal R
=
\mathbb F_2^{2n}
\setminus(\mathcal S_0\cup\{0\}).
\end{equation}
We draw $L$ independent initial times $\tau_j\sim\mathrm{Unif}[0,T_{\rm obs}]$ and run $N$ Bell-sampling experiments with $V_{\tau_j,t,r}$ in each window. Letting $N_{j,s}$ denote the count of outcome label $s$ in the $j$th window, we define the support estimator
\begin{equation}
\widehat{\mathcal S}
=
\mathcal S_0
\cup
\bigcup_{j=1}^{L}
\left\{
s\in\mathcal R:
\frac{N_{j,s}}{N}
\ge
\frac{37}{256}\mu_{\rm th}^2t^2
\right\}.
\label{eq:time_dependent_support_estimator}
\end{equation}

\begin{theorem}[Time-dependent structure learning, informal]
\label{thm:time-dependent-st}
Under the assumptions above, phase-synchronized access, and sufficiently accurate dominant-term compensation, the estimator in Eq.~\eqref{eq:time_dependent_support_estimator} satisfies
\begin{equation}
\Pr[\widehat{\mathcal S}=\mathcal S]\ge1-\delta
\end{equation}
for any target failure probability $\delta\in(0,1)$, using
\begin{equation}
L=O\left(\log\frac{m_{\max}}{\delta}\right)
\end{equation}
random observation windows and
\begin{equation}
N=O\left(
\frac{n+\log(L/\delta)}{a_{\min}^2t^2}
\right)
\end{equation}
Bell samples per window, provided the interrogation time is sufficiently short and the sampling range $T_{\rm obs}$ is sufficiently large.
\end{theorem}

A sufficient regime is $T_{\rm obs}\ge2\pi/\omega_{\min}$ and $\omega_{\max}t\le1$, alongside an appropriate bound on the short-time and compensation approximation errors. Exact conditions and proofs appear in Appendix~\ref{proof:time-dependent-st}.

A single detection stage uses $LN$ Bell samples and $rLN$ driven evolution segments. Across all stages of the hierarchical procedure, these resources accumulate to
\begin{equation}
N_{\rm Bell}^{\rm tot}
=
\sum_{j=0}^{J}L_jN_j,
\qquad
N_{\rm seg}^{\rm tot}
=
\sum_{j=0}^{J}r_jL_jN_j.
\end{equation}
By progressively compensating stronger terms, hierarchical learning lowers the residual Hamiltonian norm and permits longer interrogation times, reducing the Bell-sampling requirement. Full guarantees and complexity bounds are proven in Appendix~\ref{proof:hierarchical-support-recovery}; these counts exclude intermediate parameter estimation and ancillary control overhead.

We next turn to parameter estimation for individual Pauli terms.

\section{Parameter Estimation}
\label{sec:learning-procedure}

We analyze parameter estimation modularly, bounding the accuracy and resource cost of each subroutine in turn. Statistical failure probabilities combine via a union bound whenever each stage's assumptions hold conditioned on earlier stages succeeding, and implementation errors accumulate via standard hybrid arguments given appropriate channel-norm bounds. Algorithm~\ref{alg:parameter_learning} outlines the parameter-learning procedure for a target Pauli term, with each step detailed in the subsections below.

\par\medskip
\noindent

\begin{figure}[t]
\refstepcounter{myalgorithm}
\label{alg:parameter_learning}

\noindent
\textbf{ALGORITHM \themyalgorithm.}\quad
Parameter learning.

\vspace{4pt}

\begin{tcolorbox}[
    colback=blue!3,
    colframe=blue!35,
    boxrule=0.5pt,
    arc=1mm,
    left=5pt,
    right=5pt,
    top=5pt,
    bottom=5pt,
    width=\linewidth,
    before skip=0pt,
    after skip=0pt,
    fontupper=\footnotesize
]

\setlength{\parindent}{0pt}
\setlength{\parskip}{2pt}
\setlength{\abovedisplayskip}{3pt}
\setlength{\belowdisplayskip}{3pt}
\setlength{\abovedisplayshortskip}{2pt}
\setlength{\belowdisplayshortskip}{2pt}
\raggedright

\textbf{Input:}
Black-box access to $U(t_2,t_1)$;
target Pauli operator $P_s$;
reshaping set $\mathcal Q_s$;
prior bounds on $B_s$, $C_s$, and $\omega_s$;
and amplitude gap $C_{\min}>0$.

\textbf{Output:}
Refined estimates $\widehat B_s^{\rm ref}$,
$\widehat C_s^{\rm ref}$, and
$\widehat\omega_s$ if $C_s\neq0$.

\textbf{Procedure:}

\begin{enumerate}[
    leftmargin=1.6em,
    label=\arabic*.,
    itemsep=3pt,
    topsep=2pt,
    parsep=0pt
]

\item
\textbf{Hamiltonian reshaping.}
Apply randomized reshaping using $\mathcal Q_s$
to approximately isolate the target Hamiltonian
\[
H_s(t)=[B_s+C_s\cos(\omega_s t)]P_s.
\]

\item
\textbf{Preliminary coefficient estimation.}
Use short-time Ramsey measurements and Richardson
extrapolation to estimate $D_s=B_s+C_s$.
Estimate $B_s$ by multiscale Ramsey measurements
and compute
\[
\widehat C_s^{\rm pre}
=
\widehat D_s-\widehat B_s^{\rm pre},
\]
with error bound
$\epsilon_{\rm pre}
=\epsilon_D+\epsilon_B<C_{\min}/4$.

\item
\textbf{Modulation classification.}
If $|\widehat C_s^{\rm pre}|<C_{\min}/2$,
classify the term as purely static.
Refine $B_s$ using Ramsey phase estimation,
set $\widehat C_s^{\rm ref}=0$,
and terminate without frequency search.

Otherwise, classify the term as modulated
and construct confidence bounds
\[
0<C_{-,s}\le |C_s|
\le C_{+,s}<2C_{-,s}.
\]

\item
\textbf{Static compensation and attenuation.}
Compensate $\widehat B_s^{\rm pre}$
and choose an attenuation factor $\lambda$
to control the residual signal.
Set
\[
T_\omega=
\frac{\pi^2}{4\lambda C_{+,s}},
\]
and construct a frequency grid satisfying
$\Delta\omega T_\omega\le2r_{\rm in}$.

\item
\textbf{Quantum frequency search.}
Apply frequency-selective ESU queries,
use QSP to distinguish resonant candidates,
and perform BBHT search to obtain
$\widehat\omega_s$, with
\[
|\widehat\omega_s-\omega_s|
\le\epsilon_{\omega,s}
=\frac{r_{\rm out}}{T_\omega},
\]
under the frequency-discrimination conditions.

\item
\textbf{Coefficient refinement.}
Select interrogation times synchronized with
$\widehat\omega_s$, and apply synchronized Ramsey
measurements to refine both parameters into
$\widehat B_s^{\rm ref}$ and $\widehat C_s^{\rm ref}$
while accounting for residual frequency error
$\epsilon_{\omega,s}$.

\end{enumerate}
\end{tcolorbox}
\end{figure}

\par\medskip

\subsection{Time-Dependent Hamiltonian Reshaping}
\label{sec:time-dependent-reshaping}

After identifying the Pauli support, the next task is to estimate
the parameters associated with each supported term. Direct
estimation is generally difficult because different Pauli
operators do not necessarily commute, and their contributions to the
evolution cannot be separated by ordinary phase measurements.
To overcome this difficulty, we extend the Hamiltonian reshaping
procedure introduced in Sec.~\ref{sec:hamiltonian-reshaping}
to time dependent Hamiltonians, incorporating randomized
Pauli twirling and generalized dynamical decoupling techniques. The primary objective is to suppress
unwanted Pauli terms while preserving the time dependence
of a selected target term.

Recall that the Hamiltonian can be written as
\begin{equation}
H(t)=\sum_{s\in\mathcal S}\mu_s(t)P_s,
\qquad
\mu_s(t)=B_s+C_s\cos(\omega_s t).
\end{equation}
For a target label $s\in\mathcal S$, consider a set of
$M$ Pauli operators
$\mathcal Q_s=\{Q_i\}_{i=1}^{M}$ satisfying
\begin{equation}
\frac{1}{M}\sum_{i=1}^{M}
Q_iP_aQ_i^\dagger
=
\delta_{a,s}P_s,
\qquad a\in\mathcal S,
\end{equation}
where $\delta_{a,s}$ is the Kronecker delta.
Averaging the Hamiltonian under these conjugations
therefore eliminates all unwanted terms while retaining
the target Hamiltonian
\begin{equation}
H_s(t)=\mu_s(t)P_s.
\end{equation}

We implement this averaging through randomized Hamiltonian
reshaping. We divide the total evolution time $t$ into $L$
intervals of duration $\Delta t=t/L$, with endpoints
$t_\ell=\ell\Delta t$ for $\ell=0,\ldots,L$.
In each interval, we independently sample
$i_\ell$ uniformly from $\{1,\ldots,M\}$ and apply
$Q_{i_\ell}U_\ell Q_{i_\ell}^\dagger$,
where $U_\ell = U(t_\ell,t_{\ell-1})$ represents the time-ordered
evolution under the original Hamiltonian.

To characterize the approximation, let
$\mathcal R_\ell$ denote the ensemble averaged
quantum channel in the $\ell$th interval:
\begin{equation}
\mathcal R_\ell(\rho)
=
\frac{1}{M}\sum_{i=1}^{M}
Q_iU_\ell Q_i^\dagger
\rho
Q_iU_\ell^\dagger Q_i^\dagger.
\end{equation}
Here $\rho$ denotes an input density operator.
The resulting averaged evolution is given by
\begin{equation}
\mathcal C_{\rm resh}
=
\mathcal R_L\circ\cdots\circ\mathcal R_1.
\end{equation}
The following theorem quantifies how closely this
channel approximates the evolution generated by
the isolated target Hamiltonian.

\begin{theorem}[Time-dependent Hamiltonian reshaping]
\label{theorem:time-dependent-reshaping}
Let
\begin{equation}
\Gamma
=
\sup_{\tau\in[0,t]}\|H(\tau)\|<\infty,
\end{equation}
where $\|\cdot\|$ denotes the operator norm.
Define the ideal target channel as
\begin{equation}
\mathcal U_{\rm resh}(X)
=
e^{-\rmi A_sP_s}
X
e^{\rmi A_sP_s},
\end{equation}
where
\begin{equation}
    A_s=\int_0^t\mu_s(\tau)\,d\tau.
\end{equation}
Then
\begin{equation}
\|\mathcal C_{\rm resh}-\mathcal U_{\rm resh}\|_\diamond
\le
\left(4+2e^{\Gamma t/L}\right)
\frac{\Gamma^2t^2}{L},
\end{equation}
where $\|\cdot\|_\diamond$ denotes the diamond norm.
In particular, when $\Gamma t/L=O(1)$,
\begin{equation}
\|\mathcal C_{\rm resh}-\mathcal U_{\rm resh}\|_\diamond
=
O\left(\frac{\Gamma^2t^2}{L}\right).
\end{equation}
\end{theorem}

The proof is provided in
Appendix~\ref{proof:time-dependent-reshaping}.
The theorem demonstrates that randomized reshaping
approximates the desired isolated evolution,
with an error that decreases inversely with
the number of reshaping intervals. For a
time independent Hamiltonian, this recovers
the familiar quadratic error scaling in time.

For the periodically driven model, the isolated
Hamiltonian retains its original coefficient,
\begin{equation}
H_s(t)
=
[B_s+C_s\cos(\omega_s t)]P_s.
\end{equation}
Thus, reshaping reduces the parameter learning
problem to a single Pauli channel without
removing the periodic modulation.

In the following two subsections, we focus on
one target term and omit the index $s$, writing
$P=P_s$, $B=B_s$, $C=C_s$, and $\omega=\omega_s$.
We assume known bounds
$|B|\le B_{\max}$, $|C|\le C_{\max}$, and
$0<\omega_{\min}\le\omega\le\omega_{\max}$
whenever $C\neq0$.

The preceding analysis establishes the accuracy of
Hamiltonian reshaping for an isolated Pauli term.
For the subsequent frequency learning algorithm,
however, the reshaped evolution must also preserve
coherence across a superposition of frequency candidates.
In Appendix~\ref{app:coherent-esu}, we extend the
reshaping analysis to the joint frequency system
register and establish a rigorous channel level
implementation of the ESU \cite{Allen2025}.
By employing the same random reshaping operation across
all frequency branches within each time interval,
we show that the ensemble averaged channel
approximates the ideal frequency controlled ESU
with diamond norm error bounded by
$4\Gamma^2 T^2/L$, independently of the number
of frequency candidates. The same guarantee applies
to the inverse operation. Utilizing fresh independent reshaping
randomness for each oracle invocation, the error
accumulates at most linearly with the number $q$ of
ESU queries, yielding an overall bound
$4q\Gamma^2 T^2/L$ for the QSP and BBHT circuit.
This establishes the validity of randomized
Hamiltonian reshaping within the coherent
frequency search algorithm, while strictly distinguishing
the sensing time query complexity from the additional
control overhead required for its physical implementation.

The remaining task is to estimate these three
parameters. We begin with preliminary coefficient
estimation, which simultaneously provides the amplitude
information required for frequency search.

\subsection{Preliminary Estimation of \texorpdfstring{$B_s$}{Bs} and \texorpdfstring{$C_s$}{Cs}}

\label{sec:preliminary-estimation}

Before estimating the modulation frequency, we first
obtain approximate values of the static coefficient
and modulation amplitude. This step is necessary
because the subsequent frequency search procedure
requires static-field compensation and a known
range for the modulation amplitude. Importantly,
these preliminary estimates can be obtained without
knowing the frequency precisely.

The key observation is that the static and oscillating
contributions accumulate phase differently. For the
isolated Hamiltonian, the accumulated phase
over an interrogation time $t$ is given by
\begin{equation}
\theta(t)
=
Bt+\frac{C}{\omega}\sin(\omega t).
\end{equation}
The static contribution grows linearly with time,
whereas the oscillating contribution remains bounded.
We exploit these two distinct behaviors to estimate the
coefficients separately.

At sufficiently short times, the periodic modulation
changes only slightly. The accumulated phase therefore
approximates that generated by a constant coefficient
$D\coloneqq B+C$.
A direct short time estimate, however, contains
a systematic error arising from the variation
of the oscillating field.

To reduce this error, we perform Ramsey measurements
at interrogation times $t$ and $t/2$ and combine
the results using Richardson extrapolation~\cite{Richardson1911}
\begin{equation}
\widehat D_R
=
\frac{
4\widehat D_{\rm avg}(t/2)
-\widehat D_{\rm avg}(t)
}{3},
\label{eq:richardson}
\end{equation}
where $\widehat D_{\rm avg}(t)$ estimates the
accumulated Hamiltonian phase divided by $t$.
This combination cancels the leading short time bias,
reducing the systematic error from
$O(t^2)$ to $O(t^4)$.

This improvement allows longer interrogation
times at a given systematic error tolerance.
Nevertheless, shorter times remain more
sensitive to measurement noise. The interrogation
time and number of Ramsey measurements must
therefore be chosen to balance these competing errors.

Having estimated $D$, we next determine $B$.
Unlike the oscillating contribution, the phase
generated by the static coefficient continues
to increase with interrogation time. We exploit
this difference using a sequence of geometrically
increasing interrogation times,
\begin{equation}
t_j=2^jt_0,
\qquad j=0,\ldots,J,
\end{equation}
where $t_0$ is the initial interrogation time
and $J$ determines the longest timescale.
All measurements are synchronized with the
external drive.

At long times, the bounded oscillating contribution
becomes a smaller correction to the phase per unit
time, enabling more accurate estimation of $B$.
However, Ramsey measurements determine the phase
only modulo $2\pi$. We therefore employ multiscale
phase unwrapping: beginning with a sufficiently
short interrogation, each successive estimate
is selected consistently with the estimate
obtained at the preceding timescale.
Under suitable initial time and phase error
conditions, this procedure resolves the phase
ambiguity while exploiting longer evolution times.

Once $\widehat B$ has been obtained, the modulation
amplitude follows by subtraction,
\begin{equation}
\widehat C=\widehat D_R-\widehat B.
\end{equation}
The estimation errors are summarized below.

\begin{theorem}[Preliminary amplitude estimation,informal]
\label{thm:preliminary-estimation}
Suppose the coefficients and frequency satisfy
the stated parameter bounds. Assume sufficiently
accurate Hamiltonian reshaping and Ramsey phase
estimation, together with the conditions required
for reliable multiscale phase unwrapping.

Let $\epsilon_D$ and $\epsilon_B$ denote the
prescribed estimation errors for $D$ and $B$.
Then, with high probability, the procedure
produces estimates satisfying
\begin{equation}
|\widehat B-B|\le\epsilon_B,
\qquad
|\widehat C-C|\le\epsilon_D+\epsilon_B.
\end{equation}

For fixed parameter bounds and admissible
phase error budgets, the total Hamiltonian
evolution times required to estimate $D$
and $B$ obey
\begin{equation}
T_D^{\rm tot}
=
\widetilde O(\epsilon_D^{-9/4}),
\qquad
T_B^{\rm tot}
=
\widetilde O(\epsilon_B^{-1}),
\end{equation}
respectively. The first bound assumes that
the short time interrogation can be selected
according to the Richardson error constraint.
\end{theorem}

The notation $\widetilde O$ suppresses
logarithmic factors, including those associated
with the failure probability.

The detailed error conditions and proofs are
provided in Appendix~\ref{app:short_time}.
The results show that the static coefficient
can be estimated with Heisenberg scaling in total evolution time,
while Richardson extrapolation provides a controlled estimate
of the combined coefficient.

For frequency learning, these estimates need
not be highly precise. Their main purpose is
to bound the residual static contribution
and the modulation amplitude. In particular,
under the minimum nonzero amplitude assumption
introduced in Sec.~\ref{sec:learning_task},
sufficiently accurate preliminary estimation
allows us to distinguish purely static terms
from modulated ones. For each modulated term,
the resulting confidence interval provides
positive bounds $C_-$ and $C_+$ satisfying
\begin{equation}
0<C_-\le |C|\le C_+<2C_-.
\end{equation}
These bounds are sufficient for the frequency search
procedure developed next.

\subsection{Quantum Frequency Search with Approximate Amplitude Estimates}
\label{sec:approx-omega}

We now estimate the unknown modulation frequency using
the preliminary coefficient estimates. After compensating
for the static contribution, the residual Hamiltonian is
\begin{equation}
    H_{\rm res}(t)
    =
    [\delta B+C\cos(\omega t)]P,
    \qquad
    \delta B=B-\widehat B.
\end{equation}

To control the accumulated phase, we attenuate the
residual Hamiltonian by a prescribed factor
$\lambda\in(0,1]$ using Pauli control pulses, as described
in Lemma~\ref{lem:amplitude_attenuation}.
The resulting effective Hamiltonian is
\begin{equation}
    H_{\rm mod}(t)
    =
    [\epsilon_b+c\cos(\omega t)]P,
\end{equation}
where $\epsilon_b=\lambda\delta B$ and $c=\lambda C$.
The preliminary amplitude bounds imply
\begin{equation}
    0<\epsilon_\omega^-\le |c|
    \le\epsilon_\omega^+<2\epsilon_\omega^-,
\end{equation}
where $\epsilon_\omega^\pm=\lambda C_\pm$.
Attenuation therefore controls the signal strength
without changing its frequency or relative amplitude
uncertainty.

For each candidate frequency $\omega_k$, we apply
the sign modulation
\begin{equation}
    s_k(t)=\operatorname{sgn}[\cos(\omega_k t)]
\end{equation}
over an interrogation time
\begin{equation}
    T_\omega=\frac{\pi^2}{4\epsilon_\omega^+}.
\end{equation}
The accumulated phase is
\begin{equation}
    A_k=
    \int_0^{T_\omega}
    s_k(t)[\epsilon_b+c\cos(\omega t)]\,dt.
\end{equation}
Near-resonant candidates accumulate phase coherently,
whereas sufficiently mismatched candidates exhibit
partial cancellation.

Encoding the candidate frequencies in a quantum
register gives the ESU~\cite{Allen2025}
\begin{equation}
    U_{\rm ESU}
    =
    \sum_{k=0}^{K-1}
    |k\rangle\langle k|
    \otimes e^{\rmi A_kZ},
\end{equation}
where $Z$ acts on the sensing qubit.
The coherent implementation of this operation
is analyzed in Appendix~\ref{app:coherent-esu}.

We require the phase response to satisfy
\begin{align}
    |\omega_k-\omega|T_\omega\le r_{\rm in}
    &\Longrightarrow |A_k|\ge a_{\rm in},\\
    |\omega_k-\omega|T_\omega\ge r_{\rm out}
    &\Longrightarrow |A_k|\le a_{\rm out},
\end{align}
where $0<r_{\rm in}<r_{\rm out}$ and
$0<a_{\rm out}<a_{\rm in}\le\pi/2$.
To avoid phase aliasing in the subsequent filter,
we additionally require
$|A_k|\le\pi-a_{\rm in}$ for all candidates.

Let $W=\omega_{\max}-\omega_{\min}$ denote the
width of the prior frequency interval.
Discretizing this interval into
\begin{equation}
    K=
    \max\left\{
        1,
        \left\lceil
        \frac{WT_\omega}{2r_{\rm in}}
        \right\rceil
    \right\}
\end{equation}
equal bins and taking their midpoints as candidate
frequencies ensures that at least one candidate
satisfies the inner discrimination condition.

Since square-wave modulation contains higher odd
harmonics, frequency discrimination is not guaranteed
for arbitrary frequency intervals.
Lemma~\ref{lem:frequency-discrimination} establishes
a sufficient regime given by
\begin{equation}
    \omega_{\max}\le(3-\gamma)\omega_{\min},
    \qquad \gamma\in(0,2),
\end{equation}
and
\begin{equation}
    \epsilon_{\rm corr}
    =
    \frac{\pi}{2\omega_{\min}T_\omega}
    \left(1+\frac{1}{3\gamma}\right)
    +
    \frac{\pi B_+}{2\omega_{\min}}
    \le0.05,
\end{equation}
where $B_+$ is a known upper bound on $|\epsilon_b|$.
Under these conditions, the discrimination promises
and phase-range condition hold with
\begin{equation}
    r_{\rm in}=\frac12,\quad
    r_{\rm out}=\pi,\quad
    a_{\rm in}=0.70,\quad
    a_{\rm out}=0.40.
\end{equation}
QSP converts the ESU phase
response into an approximate acceptance flag~\cite{Allen2025}, accepting
inner candidates with high probability and suppressing
outer candidates. The resulting coherent discrimination
operation is combined with the BBHT algorithm to
identify an acceptable frequency candidate without
prior knowledge of the number of marked candidates.

\begin{theorem}[Quantum frequency search, informal]
\label{thm:frequency_search}
Under the above amplitude and frequency-discrimination
conditions, assume coherent access to $U_{\rm ESU}$
and its inverse, with sufficiently small implementation
errors. For any prescribed failure probability
$\delta\in(0,1)$, the QSP--BBHT procedure returns
a frequency estimate satisfying
\begin{equation}
    |\widehat\omega-\omega|
    <
    \frac{r_{\rm out}}{T_\omega}
    =
    O(\epsilon_\omega^+)
\end{equation}
with probability at least $1-\delta$.

For fixed discrimination thresholds, the expected
number of ESU queries, including the QSP overhead,
satisfies
\begin{equation}
    \mathbb E[N_U]=\widetilde O(\sqrt K).
\end{equation}
When $W=\Omega(\epsilon_\omega^+)$, the corresponding
expected total sensing time is
\begin{equation}
    \mathbb E[T_{\rm tot}]
    =
    \widetilde O\left(
        \frac{\sqrt W}{(\epsilon_\omega^+)^{3/2}}
    \right).
\end{equation}
\end{theorem}

Here $\widetilde O$ suppresses logarithmic factors,
with constants depending on the discrimination gap.
The detailed construction and proof are provided in
Appendix~\ref{proof:frequency_search}.

The theorem establishes a quadratic reduction in
ESU query complexity relative to sequential candidate
testing at the same frequency resolution \cite{Allen2025}. This
advantage does not necessarily extend to the total
physical implementation cost, which includes
Hamiltonian reshaping, signal attenuation, and
frequency-controlled pulses.

The resulting frequency estimate is subsequently
used to refine the static coefficient and modulation
amplitude.

\subsection{High Precision Refinement of \texorpdfstring{$B_s$}{Bs}
and \texorpdfstring{$C_s$}{Cs}}
\label{sec:coefficient-refinement}

Once the modulation frequency has been estimated,
we refine the coefficients $B_s$ and $C_s$ using
interrogation times corresponding to integer multiples
of the estimated modulation period,
\begin{equation}
    t_m=\frac{2\pi m}{\widehat\omega_s},
    \qquad m=1,2,\ldots.
\end{equation}
When $\widehat\omega_s=\omega_s$, the oscillating
contribution vanishes over each interrogation window,
yielding the effective static Hamiltonian
\begin{equation}
    H_{\rm eff,s}^{(B)}=B_sP_s.
\end{equation}

To refine $C_s$, we instead apply the sign modulation
\begin{equation}
    y_s(t)=
    \operatorname{sgn}[\cos(\widehat\omega_st)].
\end{equation}
Under perfect frequency matching, this control cancels
the static contribution and rectifies the oscillating
signal, yielding
\begin{equation}
    H_{\rm eff,s}^{(C)}=\frac{2C_s}{\pi}P_s.
\end{equation}
Both refinement tasks therefore reduce to single-parameter
phase estimation. Starting from the preliminary coefficient
estimates, robust phase estimation~\cite{kimmel15robust}
uses progressively longer interrogation times to improve
the precision.

In practice, the frequency mismatch
$\delta\omega_s\coloneqq\widehat\omega_s-\omega_s$
introduces systematic errors into both procedures.
The following theorem quantifies their effects.

\begin{theorem}[High precision amplitude refinement, informal]
\label{thm:amplitude-refinement}
Assume that the preliminary coefficient estimates resolve
the initial phase ambiguities and that the measurement,
control, and frequency-induced phase errors remain within
the phase-unwrapping tolerance.

Let $T_B$ and $T_C$ denote the maximum interrogation
times for refining $B_s$ and $C_s$, respectively.
The refined estimates satisfy
\begin{align}
    |\widehat B_s^{\rm ref}-B_s|
    &=
    O\left(
        \frac1{T_B}+|\delta\omega_s|
    \right),\\
    |\widehat C_s^{\rm ref}-C_s|
    &=
    O\left(
        \frac1{T_C}
        +|\delta\omega_s|
        +(\delta\omega_sT_C)^2
    \right),
\end{align}
where the amplitude and frequency bounds are treated
as fixed constants. In particular, frequency accuracies
\begin{equation}
    |\delta\omega_s|=O(T_B^{-1}),
    \qquad
    |\delta\omega_s|=O(T_C^{-3/2}),
\end{equation}
with sufficiently small prefactors, are sufficient to
preserve inverse-time accuracy for $B_s$ and $C_s$,
respectively.
\end{theorem}

The proof and precise phase-unwrapping conditions are
provided in Appendix~\ref{app:refinement}.
The theorem reveals an asymmetry between the two
refinement procedures: modulation-amplitude refinement
is more sensitive to accumulated frequency mismatch.
Since the frequency-search accuracy scales as
$O(T_\omega^{-1})$, choosing
$T_\omega=\Theta(T_C^{3/2})$ with a sufficiently large
prefactor is sufficient to support $O(T_C^{-1})$
amplitude refinement. This additional sensing cost
means that inverse-time refinement accuracy does not
necessarily imply Heisenberg-limited scaling with
respect to the total sensing time of the complete
learning procedure.

\section{Numerical examples}
\label{sec:numerical}

We use single-qubit and three-qubit Hamiltonians to illustrate the learning procedure as a proof of principle under idealized control. To benchmark our analytical guarantees against stringent conditions, we deliberately select worst-case parameter regimes that saturate our theoretical bounds, whereas in practical implementations the required parameters and resource overheads can be significantly smaller. The simulation code and data are available in Ref.~\cite{code2026}. 

For structure learning, we compute Bell-outcome probabilities directly from short-time propagators and sample measurement counts from the corresponding multinomial distributions. Coefficient estimation and refinement use $10^9$ simulated shots per Ramsey quadrature at each interrogation time, assuming ideal Hamiltonian reshaping, with statistical noise introduced via binomial sampling of Ramsey outcomes. Frequency learning relies on ideal coherent ESU queries, QSP filtering, and BBHT search. We model signal attenuation by directly rescaling the effective interaction amplitude, while addressing finite-control errors analytically.

All estimators operate within the prescribed parameter bounds and pass unrounded estimates between consecutive stages. The ground-truth parameters are used solely to generate simulated measurement data and evaluate estimation accuracy, including the frequency-error verification in Sec.~\ref{sec:three-qubit-attenuation}. Finally, QSP filters are synthesized numerically and certified in floating-point arithmetic over the target phase intervals using a discrete sampling grid combined with the Lipschitz derivative bound $\|\partial_\phi U_{\rm QSP}\|\le d$, where $d$ denotes the QSP polynomial degree.

\subsection{Single-qubit Hamiltonian}
\label{sec:single-qubit-example}

We first consider a single qubit with a static transverse
field and a periodically modulated longitudinal field,
\begin{equation}
H_1(t)=AX+[B+C\cos(\omega t)]Z.
\label{eq:single-qubit-hamiltonian}
\end{equation}
We set $(A,B,C,\omega)=(0.8,0.3,0.1,9.8)$,
with prior bounds
$|A|\le1$, $|B|\le0.5$, $|C|\le0.12$,
and $\omega\in[8.5,11]$.

For structure learning, we sample 35 initial times uniformly
from $[0,2\pi/8.5]$, using a window duration of
$\tau = 5.95\times10^{-4}$ and $10^7$ Bell shots per window.
The total sample budget is $3.5\times10^8$ per run.
The support $\{X,Z\}$ is correctly recovered in all
500 Monte Carlo trials. For comparison, with
$a_{\min}=0.1$, $m_{\max}=3$, and $\delta=0.02$,
the theoretical sufficient budget is approximately
$7.5\times10^{12}$ shots per window.

We then estimate the coefficients using ideal Hamiltonian
reshaping and finite Ramsey counts. The static $X$ coefficient
is recovered as $\widehat A\approx0.8000$. For the $Z$ term,
Richardson extrapolation with interrogation time $0.08$
estimates $B+C$, while multiscale Ramsey measurements
up to $8\pi$ estimate $B$. Their difference provides
the preliminary estimate of $C$.

We search 64 frequency candidates in $[8.5,11]$.
No attenuation is required.
With an ESU interrogation time $T_\omega\approx23.84$
and a degree-17 QSP filter, BBHT search uses
204 ESU queries and returns
\begin{equation}
\widehat\omega=9.730,
\qquad
\epsilon_\omega\approx0.1021,
\label{eq:single-qubit-frequency}
\end{equation}
where \(\epsilon_\omega=r_{\mathrm{out}}/T_\omega\) is the
frequency error bound used in subsequent coefficient refinement.
Here \(r_{\mathrm{out}}\) is the numerically selected outer
detuning threshold, with \(r_{\mathrm{out}}\approx 2.434\) in
this example.

\begin{figure}[tb]
\centering
\includegraphics[width=\columnwidth]{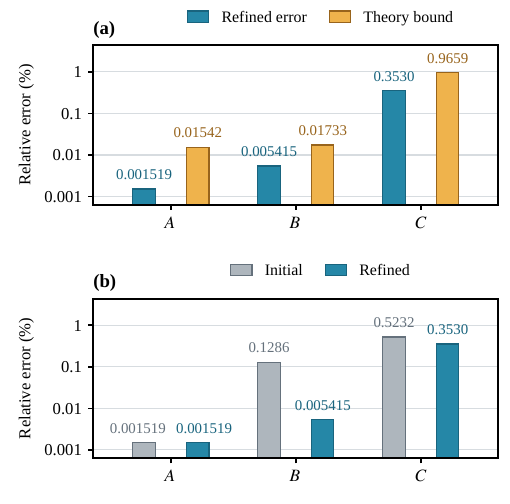}
\caption{
Single-qubit relative coefficient errors using $10^9$ simulated
shots per Ramsey quadrature.
(a) Refined actual relative errors (blue) and theoretical relative
bounds (yellow).
(b) Initial (gray) and refined (blue) actual relative errors.
The actual relative errors and theoretical relative bounds are
$100|\widehat{\theta}-\theta|/|\theta|$ and
$100\epsilon_\theta/|\theta|$, respectively.
The estimate of $A$ is unchanged during refinement.
Both panels use logarithmic vertical scales.
}
\label{fig:single-qubit-refinement}
\end{figure}

We refine $B$ and $C$ using interrogation times
$t_m=2\pi m/\widehat\omega$, accounting for
the frequency uncertainty. The maximum interrogation
times are approximately $82.65$ for $B$ and $9.690$ for $C$.
As shown in Fig.~\ref{fig:single-qubit-refinement}(b),
the relative error of $B$ decreases from
$0.1286\%$ to $0.005415\%$, while that of $C$
decreases from $0.5232\%$ to $0.3530\%$.
Panel (a) compares the refined actual relative errors with the
theoretical relative bounds. For a nonzero true coefficient $\theta$,
these quantities are $100|\widehat\theta-\theta|/|\theta|$ and
$100\epsilon_\theta/|\theta|$, respectively, where $\epsilon_\theta$
is the reported absolute error bound. All three refined errors
lie below their respective bounds.

These coefficient errors correspond to one finite-shot statistical
realization, rather than averages over the 500 structure-learning
trials. Finite-control errors are not included in these simulations.

\subsection{Three-qubit example}
\label{sec:three-qubit-example}

We next consider the three-qubit Hamiltonian
\begin{equation}
H_2(t)=\sum_{s\in\mathcal S}[B_s+C_s\cos(\omega_s t)]P_s,
\label{eq:three-qubit-hamiltonian}
\end{equation}
with $\mathcal S=\{XII,IXX,ZXY\}$.
The parameters are
\begin{equation}
\begin{aligned}
(B_{XII},C_{XII},\omega_{XII})
&=(0.72,0.08,1.037),\\
(B_{IXX},C_{IXX},\omega_{IXX})
&=(0.36,0.04,1.217),\\
(B_{ZXY},C_{ZXY},\omega_{ZXY})
&=(0.145,0.015,1.463).
\end{aligned}
\label{eq:three-qubit-parameters}
\end{equation}
We assume prior bounds $|B_s|\leq0.8$, $|C_s|\leq0.1$,
and $\omega_s\in[1,1.5]$.

The single-pass baseline starts from an empty support. We sample 35 initial times uniformly from $[0,2\pi]$ and use a window duration of $2.14\times10^{-4}$. Each window uses $2\times10^8$ Bell shots, for a total of $7\times10^9$ shots per run. We use $2\times10^8$ Bell shots per window, for a total of
$7\times10^9$ shots per run. At this sampling budget, the
single-pass procedure recovered the complete Pauli support
in 499 of 500 Monte Carlo trials. For comparison, with $a_{\min}=0.1$, $m_{\max}=3$, and $\delta=0.02$, the theoretically sufficient budget is approximately $7.5\times10^{13}$ Bell shots per window.

On the same three-qubit Hamiltonian, we test the hierarchical
procedure in
\hyperref[alg:hierarchical-structure]{Algorithm~\ref*{alg:hierarchical-structure}}
using three amplitude thresholds: $0.60$, $0.30$, and $0.10$.
Each round uses 35 Bell-sampling windows to propose Pauli terms
and 35 independent windows to verify them against the short-time
probability bound for absent terms. In the first two rounds,
a verified term is added if its estimated lower bound on
$\max\{|B_s|,|C_s|\}$ meets the current threshold. We then use the
estimated coefficients and frequencies to compensate the evolution
in the next round. The final round uses $a_{\min}=0.10$ to set the
sampling parameters and adds all remaining verified candidates. At $10^{10}$ simulated Bell shots per window, each three-round
trial uses $2.10\times10^{12}$ shots. Under ideal control and using
$10^9$ simulated shots per Ramsey quadrature, all 50 Monte Carlo
trials recover
the full Pauli support, adding $XII$, $IXX$,
and $ZXY$ in that order. These recovery rates are empirical
for the chosen Hamiltonian and sampling budgets; they do not establish
a uniform recovery guarantee below the theoretical sufficient budgets.

For the single-pass baseline, we isolate each recovered Pauli term
by ideal Hamiltonian reshaping. We estimate $B_s+C_s$ by Richardson
extrapolation at interrogation time $0.2$ and estimate $B_s$ using
multiscale Ramsey measurements up to $40\pi$. Subtracting these
estimates yields the preliminary modulation amplitudes. The
oscillating contribution is nonzero at the longest interrogation
time for each of the chosen frequencies.

\begin{figure}[!t]
  \centering
  \includegraphics[width=\columnwidth]{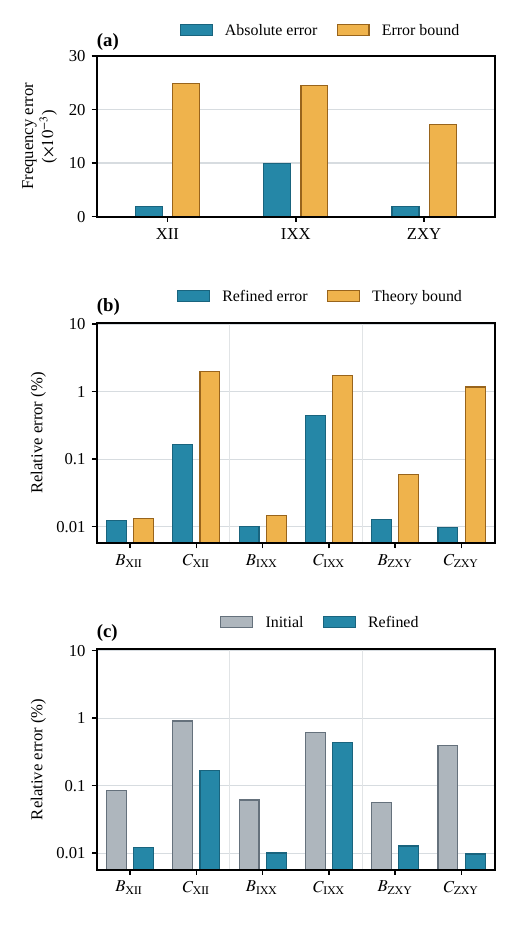}
  \caption{Frequency and coefficient errors for the three-qubit
  single-pass baseline. The frequency search uses preliminary
  coefficients estimated from finite-shot Ramsey data and ideal
  coherent ESU queries. Preliminary estimation and coefficient
  refinement use $10^9$ simulated shots per Ramsey quadrature.
  (a) Absolute frequency errors and the corresponding theoretical
  bounds $\epsilon_{\omega,s}$ used in coefficient refinement.
  The errors are computed from unrounded frequency estimates.
  (b) Refined coefficient relative errors (blue) and their
  theoretical relative bounds (yellow).
  (c) Initial (gray) and refined (blue) coefficient relative errors.
  Panels (b) and (c) show the errors in the static coefficients
  $B_s$ and modulation amplitudes $C_s$ from a single finite-shot
  realization and use logarithmic vertical scales.}
  \label{fig:three-qubit-coefficients}
\end{figure}

We search 64 candidate frequencies in $[1,1.5]$. For
$\mathrm{XII}$, $\mathrm{IXX}$, and $\mathrm{ZXY}$, the attenuation
factors are approximately $0.304$, $0.590$, and $1$, and the searches
use $408$, $204$, and $68$ ESU queries, respectively. The estimated
frequencies are $1.035$, $1.207$, and $1.465$, compared with the true
values of $1.037$, $1.217$, and $1.463$, respectively.
Fig.~\ref{fig:three-qubit-coefficients}(a) compares the absolute
frequency errors with the bounds $\epsilon_{\omega,s}$ used in
coefficient refinement. The absolute errors, computed from the
unrounded estimates, are $0.001844$, $0.009969$, and $0.001844$,
below their respective bounds of $0.02485$, $0.02452$, and $0.01722$.

We refine the coefficients using synchronized interrogation times
$t_{s,m}=2\pi m/\widehat{\omega}_s$ and account for frequency
uncertainty when updating the coefficient intervals.
Fig.~\ref{fig:three-qubit-coefficients}(b) compares the refined
relative errors with their theoretical bounds, and panel (c)
compares the initial and refined relative errors. With $10^9$
simulated shots per Ramsey quadrature, the relative errors in $B_s$
for $\mathrm{XII}$, $\mathrm{IXX}$, and $\mathrm{ZXY}$ decrease from
$0.08510\%$, $0.06133\%$, and $0.05610\%$ to $0.01225\%$,
$0.01002\%$, and $0.01276\%$, respectively. The corresponding
relative errors in $C_s$ decrease from $0.9051\%$, $0.6064\%$, and
$0.3922\%$ to $0.1655\%$, $0.4391\%$, and $0.009703\%$,
respectively. All six refined coefficient errors lie below their
respective theoretical bounds. These coefficient errors are from
a single finite-shot realization.

\subsection{Effect of attenuation on frequency learning and refinement}
\label{sec:three-qubit-attenuation}

Finally, we examine how signal attenuation affects frequency
learning and coefficient refinement. We consider the
$IXX$ term with $\omega_{IXX}=1.217$ and
fix its sampled preliminary coefficient estimates. For attenuation
factors
\[
\lambda\in\{0.05,0.075,0.10,0.15,0.20,0.30,0.40,0.60\},
\]
we adjust the interrogation time, frequency grid, and QSP filter. The correction bound satisfies $\epsilon_{\rm corr}\le 0.05$
at every setting. We use a numerically synthesized degree-17
QSP filter for each setting.

For each attenuation factor, we perform ten BBHT searches
with a per-search target failure probability of $0.01$.
Both preliminary coefficient estimation and refinement use
$10^9$ simulated shots per Ramsey quadrature. In this numerical benchmark, we compare each
returned frequency with the true frequency and pass estimates
within the designed error bound to coefficient refinement.
This comparison is an offline benchmark check, rather than
information supplied to the frequency estimator. Refinement uses interrogation-time caps of $T_B^{\max}=1024$
and $T_C^{\max}=256$ and a model phase-error budget of $0.2$
for $C$. All eighty trials passed the frequency check and
completed refinement. Statistics are computed over successful trials,
conditional on the shared preliminary coefficient estimates.

Between $\lambda=0.6$ and $\lambda=0.05$, the mean frequency
relative error decreases from approximately $0.520\%$ to
$0.0722\%$, while the mean relative error of the refined $C$
decreases from $0.288\%$ to $0.0423\%$. The refined $B$
reaches its smallest mean relative error among these settings,
approximately $0.000961\%$, at $\lambda=0.30$.

\begin{figure}[t]
\centering
\includegraphics[width=\columnwidth]{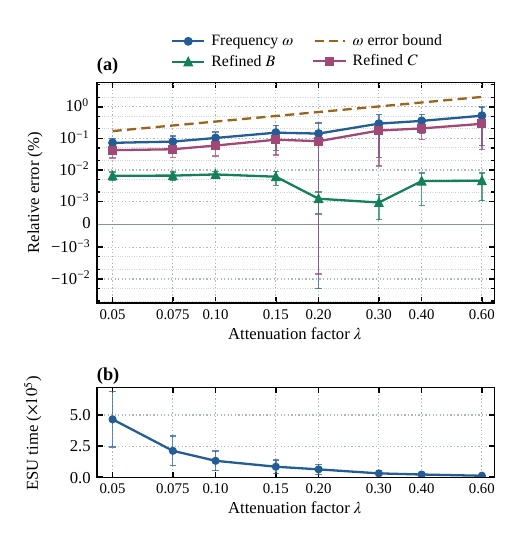}
\caption{Effect of attenuation on the detuned $\mathrm{IXX}$ term.
For each attenuation factor, ten frequency searches were performed,
with $10^9$ simulated shots per Ramsey quadrature for preliminary
estimation and refinement.
(a) Mean relative errors of the estimated frequency $\omega$ and
the refined coefficients $B$ and $C$. For each parameter $\theta$,
the relative error is $100|\widehat{\theta}-\theta|/|\theta|$.
The yellow dashed line shows the theoretical relative frequency
bound $100\epsilon_\omega/|\omega|$.
(b) Mean total ESU evolution time for frequency search,
$T_\omega\overline{Q}$, where $\overline{Q}$ is the mean number
of ESU queries. This time excludes the Bell and Ramsey stages.
Error bars show one sample standard deviation across successful
trials, conditional on the shared preliminary estimates.
Both horizontal axes are logarithmic. The vertical axis is
symmetric logarithmic in (a) and linear in (b).
Straight segments connect the computed points.}
\label{fig:three-qubit-attenuation}
\end{figure}

The precision improvement between these endpoint settings requires
greater frequency-search resources. The mean ESU query count
increases from approximately 126 to 394, while the interrogation
time per query increases from approximately 98.2 to 1179.
For trial $i$, the total frequency-search ESU evolution time is
$\mathcal T_i=T_\omega Q_i$, where $Q_i$ is the ESU query count.
Its mean increases from approximately $1.24\times10^4$ to
$4.65\times10^5$. This resource excludes the Bell and Ramsey
stages. Fig.~\ref{fig:three-qubit-attenuation} summarizes these
trade-offs. Error bars show one sample standard deviation
across the ten successful trials at each setting, rather than a
theoretical error bound or a confidence interval for the mean.

\section{Conclusion}
\label{sec:conclusion}

We have developed a unified framework for learning Hamiltonians with periodically modulated Pauli coefficients, reconstructing their unknown interaction structure, static coefficients, modulation amplitudes, and frequencies. By integrating Hamiltonian learning techniques with quantum sensing, our approach extends structure identification and parameter estimation beyond time-independent systems. A central ingredient is the use of randomized, short-time observation windows to detect oscillating Pauli terms that might otherwise be obscured by temporal cancellation. Time-dependent Hamiltonian reshaping then isolates individual terms so that their parameters can be estimated independently.

For each isolated term, preliminary Ramsey measurements estimate both its static and oscillating contributions. These initial values guide static-field compensation and signal attenuation, enabling frequency discrimination without requiring exact prior knowledge of the modulation amplitude. We then combine frequency-selective sensing, quantum signal processing (QSP), and quantum search to pinpoint the unknown frequency. Given suitable discrimination conditions and coherent oracle access, this subroutine achieves a quadratic speedup in frequency-search queries over sequential candidate testing. Once the frequency is identified, synchronized Ramsey measurements refine the static and oscillating coefficients, supported by explicit bounds that account for residual frequency uncertainty.

Our theoretical analysis establishes rigorous guarantees across all stages of the protocol: support recovery, time-dependent Hamiltonian reshaping, preliminary parameter estimation, frequency search, and coefficient refinement. In particular, frequency estimation accuracy improves inversely with the interrogation time of a single sensing query. Furthermore, we show that residual frequency uncertainty affects the refinement of static and oscillating coefficients unequally, with the latter demanding tighter frequency precision to preserve inverse-time scaling. Together, these findings clarify how sequential stages depend on one another and establish concrete precision budgets across the full reconstruction pipeline.

Numerical simulations of single- and three-qubit Hamiltonians illustrate the reconstruction procedure under idealized sensing and control assumptions, highlighting how signal attenuation shapes frequency uncertainty, coefficient refinement, and overall sensing overhead. While our quadratic query speedup holds within the coherent oracle model, the ancillary costs of Hamiltonian reshaping, signal attenuation, and coherent control may constrain the net physical resource advantage. Deriving tighter end-to-end resource bounds and evaluating protocol performance under realistic control imperfections remain important avenues for future work.

Overall, this work extends structure-agnostic Hamiltonian learning beyond static interactions to periodically modulated many-body systems. By combining randomized temporal sampling, hierarchical compensation, and coherence-preserving Hamiltonian reshaping, our framework transforms the reconstruction of unknown, potentially noncommuting interactions into a collection of controllable quantum sensing tasks. Beyond the specific learning problem considered here, our results establish a methodological connection between Hamiltonian learning and algorithmic quantum sensing, demonstrating how coherent quantum algorithms can be incorporated into the characterization of unknown many-body dynamics. This perspective opens new avenues for developing quantum-enhanced learning protocols for more general time-dependent Hamiltonians.

\section{Acknowledgments}

This work was supported by the National Natural Science Foundation of China  (NSFC) under Grants No. 12604757, No. 12374247 and No. 11974235, the institutional research funding of Shanghai University
(Project No.~N.14-G204-26-603), as well as by the Shanghai Municipal Science and Technology Major Project (Grant No. 2019SHZDZX01-ZX04).

\bibliography{ref}

\clearpage
\onecolumngrid
\appendix

\section{Algorithm subroutines}

\subsection{Bell Sampling}
\label{sec:bell-sampling}

Identifying the Pauli support of an unknown Hamiltonian
is the first step in our learning framework.
Directly measuring all possible Pauli operators is
inefficient, particularly when the Hamiltonian is sparse
but its support is unknown.
Bell sampling provides an
efficient alternative by converting the Pauli coefficients
of a short-time evolution operator into measurement
probabilities. This allows us to identify candidate
Hamiltonian terms without probing each Pauli operator
individually.

Bell sampling is a joint measurement in the Bell basis.
The four standard Bell states are
\begin{equation}
\begin{aligned}
|\Phi^\pm\rangle
=\frac{|00\rangle\pm|11\rangle}{\sqrt{2}},\qquad
|\Psi^\pm\rangle
=\frac{|01\rangle\pm|10\rangle}{\sqrt{2}}.
\end{aligned}
\end{equation}
For an $n$-qubit system, we prepare $n$ Bell pairs
between the system and an ancillary register,
\begin{equation}
|\Phi^+\rangle^{\otimes n}
=
\bigotimes_{k=1}^n
\frac{|00\rangle_k+|11\rangle_k}{\sqrt{2}}.
\end{equation}
For each binary string $x\in\bbF_2^{2n}$,
define the corresponding Pauli string
\begin{equation}
P_x=
\prod_{k=1}^n
\rmi^{x_kx_{k+n}}X_k^{x_k}Z_k^{x_{k+n}}.
\end{equation}
Any $n$-qubit unitary can be expanded as
\begin{equation}
U=\sum_{x\in\bbF_2^{2n}}u_xP_x,
\qquad
u_x=2^{-n}\operatorname{Tr}(P_xU).
\end{equation}
Applying $U$ to the system while leaving the
ancilla unchanged gives
\begin{equation}
(U\otimes I)|\Phi^+\rangle^{\otimes n}
=
\sum_{x\in\bbF_2^{2n}} u_x(P_x\otimes I)|\Phi^+\rangle^{\otimes n}.
\end{equation}
Since different Pauli strings generate mutually
orthogonal Bell-basis states, Bell measurements
on all system--ancilla pairs produce the Pauli
label $x$ with probability $p_x=|u_x|^2$.

To understand how this measurement reveals
Hamiltonian structure, consider a Hamiltonian
$H=\sum_x h_xP_x$.
For a sufficiently short evolution time $t$,
\begin{equation}
U(t)=e^{-\rmi Ht}
\approx I-\rmi tH.
\end{equation}
Consequently, for each nonidentity Pauli string,
\begin{equation}
u_x(t)\approx-\rmi th_x,
\qquad
p_x(t)\approx t^2|h_x|^2.
\label{eq:bell-short-time}
\end{equation}

\subsection{Hamiltonian Reshaping}
\label{sec:hamiltonian-reshaping}
Hamiltonian reshaping is employed to isolate each target Pauli
component by applying a sequence of control operations that
modifies the signs of non-target Pauli terms
~\cite{Huang2023Heisenberg,Viola1999,Zhou2023}.
Suppose the Hamiltonian is
\begin{equation}
H = \sum_{x \in \caS} h_x P_x,
\end{equation}
where $\caS$ is a subset of $\bbF_2^{2n}$ and $h_x \neq 0$ for all $x\in \caS$. To isolate a target Pauli term $h_s P_s$, we choose a fixed sequence of reshaping operators
\begin{equation}
\caQ_s = \{Q_1, Q_2, \dots, Q_M\},
\end{equation}
and define the reshaping channel as
\begin{equation}
\Lambda_{\rm resh}(X)
\coloneqq 
\frac{1}{M}
\sum_{m=1}^M
Q_m X Q_m^\dagger.
\end{equation}
The channel satisfies $\Lambda_{\rm resh}(P_x) = \delta_{x,s}P_x$ for all $x\in\bbF_2^{2n}\setminus\{0\}$. Thus, applying it to the Hamiltonian gives
\begin{equation}
H_{\mathrm{eff}}
=
\Lambda_{\rm resh}(H)
=
h_s P_s.
\end{equation}
The reshaping sequence preserves the target Pauli term while averaging out all non-target terms, yielding an effective single-term Hamiltonian for subsequent coefficient estimation. Quantitatively, if the total evolution time $t$ is divided into $r_2$ reshaping cycles, with each cycle having duration $\tau = t/r_2$,
then the error between the actual fixed-sequence evolution channel and the ideal target evolution channel satisfies
\begin{equation}
\epsilon_{\mathrm{resh}}
\le
\frac{M-1}{M}
\frac{\Vert H\Vert^2 t^2}{r_2}.
\end{equation}

\subsection{Elementary Sensing Unit for Frequency-Selective Phase Response}

The ESU is designed to convert
frequency estimation into a coherent discrimination problem.
A central difficulty in detecting an oscillating signal is
that its positive and negative contributions tend to cancel
over long interrogation times, preventing the accumulated
phase from growing coherently.
To overcome this limitation, the ESU uses controlled
dynamical decoupling to construct a frequency-dependent
modulation function $s_k(t)$ for each candidate frequency
$\omega_k$~\cite{Allen2025}.
The objective is to enhance the accumulated phase when
the candidate matches the unknown frequency, while
suppressing the response to mismatched candidates.
This frequency-selective phase response provides the
input needed for the subsequent QSP
and frequency search.

To illustrate the principle, consider the signal Hamiltonian
\begin{equation}
H_Z(t)=C\cos(\omega t)Z,
\end{equation}
where $\omega$ is the unknown frequency.
We introduce a frequency register whose basis states
$|k\rangle$ encode candidate frequencies $\omega_k$.
For each candidate, controlled $X$ pulses are applied
at the zeros of $\cos(\omega_k t)$,
corresponding to the control Hamiltonian~\cite{Viola1999}
\begin{equation}
H_c(t)
=
\sum_k
|k\rangle\langle k|
\otimes
\frac{\pi}{2}
\sum_{n\geq 0}
\delta\left(
t-\frac{(2n+1)\pi}{2\omega_k}
\right)X.
\end{equation}
Each pulse reverses the sign of the signal Hamiltonian
in the toggling frame. Defining
\begin{equation}
N_k(t)
=
\sum_{n\geq 0}
\Theta\left(
t-\frac{(2n+1)\pi}{2\omega_k}
\right),
\end{equation}
the resulting modulation function is
\begin{equation}
s_k(t)
=
(-1)^{N_k(t)}
=
\operatorname{sgn}[\cos(\omega_k t)].
\end{equation}
Each pulse generated by $H_c(t)$ implements $-\rmi X$.
Consequently, in addition to correcting the final Pauli
frame, we apply the known frequency-register phase
correction
\begin{equation}
    D_{\rm phase}
    =
    \sum_k \rmi^{N_k(T)}|k\rangle\langle k|.
\end{equation}
Equivalently, the pulses may be implemented as exact
controlled-$X$ gates. After these corrections, the
effective Hamiltonian in the $k$th frequency branch is
\begin{equation}
H_k^{\rm ESU}(t)
=
C s_k(t)\cos(\omega t)Z.
\end{equation}
The accumulated phase over an interrogation time $T$ is
\begin{equation}
\phi_k(T)
=
C\int_0^T s_k(t)\cos(\omega t)\,dt.
\end{equation}

The key observation is that the modulation function
converts frequency matching into constructive phase
accumulation. When $\omega_k=\omega$, we have
\begin{equation}
s_k(t)\cos(\omega t)
=
|\cos(\omega t)|,
\end{equation}
so the signal contributions add coherently and
$\phi_k(T)\approx 2CT/\pi$ for sufficiently long
interrogation times.
For mismatched candidates, the modulation is generally
not synchronized with the signal, leading to partial
cancellation and a reduced phase response.
Thus, the ESU transforms the unknown frequency into
a candidate-dependent phase that can be processed
coherently. This provides the physical mechanism
underlying the frequency-selective discrimination
implemented by QSP in the next stage.

\subsection{Principle of Quantum Signal Processing}
\label{sec:qsp-principle}

The frequency-selective sensing procedure described above
produces different accumulated phases for different candidate
frequencies. Candidates close to the true modulation frequency
generate a relatively large phase, whereas sufficiently distant
candidates produce a smaller response. However, this phase
difference does not directly provide the binary discrimination
required for quantum search. We therefore use quantum signal
processing (QSP) to transform the phase response into an
approximate acceptance flag while preserving coherence across
the frequency register.

QSP provides a systematic way to implement polynomial
transformations of a signal parameter through a sequence of
elementary signal-dependent rotations and adjustable phase
rotations~\cite{Martyn2021,Allen2025}. Its key feature is that
the transformation is controlled by a set of phase angles,
which can be designed to approximate a desired bounded
polynomial. This allows QSP to amplify the distinction
between different ranges of an input signal without
measuring the signal after each operation.

In our setting, the ESU generates
a phase $A_k$ for each candidate frequency indexed by $k$.
The corresponding sensor evolution is
$e^{\rmi A_k Z}$, which can be converted into an
$X$-axis rotation by conjugation with Hadamard gates.
To describe the QSP construction, consider the elementary
signal unitary $W(\alpha)=e^{\rmi\alpha X}$,
where $\alpha$ is the accumulated signal phase and
$X$ denotes the Pauli-$X$ operator.

For a sequence of $d$ signal rotations, QSP implements
\begin{equation}
U_{\boldsymbol{\phi}}(\alpha)
=
e^{\rmi\phi_0Z}
\prod_{j=1}^{d}
\left[
W(\alpha)e^{\rmi\phi_jZ}
\right],
\label{eq:qsp-sequence}
\end{equation}
where $Z$ is the Pauli-$Z$ operator and
$\boldsymbol{\phi}=(\phi_0,\ldots,\phi_d)$
is a set of adjustable real phase angles.
The resulting unitary takes the form
\begin{equation}
U_{\boldsymbol{\phi}}(\alpha)
=
\begin{pmatrix}
P(\cos\alpha)
&
\rmi Q(\cos\alpha)\sin\alpha
\\
\rmi Q^*(\cos\alpha)\sin\alpha
&
P^*(\cos\alpha)
\end{pmatrix},
\label{eq:qsp-polynomial-form}
\end{equation}
where $P$ and $Q$ are generally complex-valued
polynomials of degrees at most $d$ and $d-1$,
respectively. Unitarity requires
\begin{equation}
|P(x)|^2+(1-x^2)|Q(x)|^2=1,
\qquad x\in[-1,1].
\label{eq:qsp-unitarity}
\end{equation}
The polynomials also obey parity constraints
determined by the sequence degree. Hence, with input state $|0\>$, the QSP circuit gives state $P(\cos \alpha)|0\> + \rmi Q^*(\cos\alpha)\sin\alpha |1\>$. With proper choice of $P$, we obtain an approximate Grover-iterate oracle.

\subsection{Grover Search and the BBHT Algorithm}
\label{sec:grover-bbht}

Grover's algorithm provides a quadratic improvement
in the query complexity of searching for marked
states among $N$ candidates~\cite{Grover1996,Grover1997}.
In our frequency-learning framework, the Elementary
Sensing Unit (ESU) generates a frequency-dependent
phase response, which QSP
transforms into an approximate phase oracle that
marks candidate frequencies consistent with the
unknown signal. We then use Grover search to amplify
these marked candidates. However, the number of
marked frequencies is generally unknown, making
it difficult to determine the optimal number of
Grover iterations. To overcome this difficulty,
we employ the BBHT algorithm, which achieves quadratic search
speedup without prior knowledge of the number
of marked states.

Consider a search register initialized in the
uniform superposition
\begin{equation}
|\psi_s\rangle
=
\frac{1}{\sqrt{N}}
\sum_{x=0}^{N-1}|x\rangle.
\end{equation}
A phase oracle $O_f$ distinguishes marked states
according to
\begin{equation}
O_f|x\rangle=(-1)^{f(x)}|x\rangle,
\end{equation}
where $f(x)=1$ for marked states and $f(x)=0$
otherwise. Together with the diffusion operator
$R=2|\psi_s\rangle\langle\psi_s|-I$,
the Grover iterate $G=RO_f$ amplifies the marked
components. If the number of marked states $M$
is known, a marked state can be found using
$O(\sqrt{N/M})$ oracle queries.

The BBHT algorithm extends this quadratic speedup
to the case of unknown $M$. More generally, let
$O_B$ prepare
\begin{equation}
O_B|0\rangle
=
\sqrt{p}\,|\Psi_{\rm good}\rangle
+
\sqrt{1-p}\,|\Psi_{\rm bad}\rangle,
\end{equation}
where $0<p\leq1$ is unknown and $\Pi$ projects
onto the good subspace:
\begin{equation}
\Pi|\Psi_{\rm good}\rangle=|\Psi_{\rm good}\rangle,
\qquad
\Pi|\Psi_{\rm bad}\rangle=0.
\end{equation}
Define the reflections
\begin{equation}
R_0=I-2|0\rangle\langle0|,
\qquad
R_\Pi=I-2\Pi,
\end{equation}
and the corresponding Grover iterate
\begin{equation}
G=-O_B R_0 O_B^\dagger R_\Pi.
\end{equation}
Starting with $m=1$, BBHT randomly chooses
$j\in\{0,\ldots,\lceil m\rceil-1\}$, prepares
$O_B|0\rangle$, and applies $G^j$ before
measuring $\{\Pi,I-\Pi\}$. If the outcome
belongs to the good subspace, the algorithm
terminates; otherwise, it increases
$m\leftarrow\lambda m$, where $1<\lambda<4/3$,
and repeats. Randomizing the iteration count
prevents the systematic overshooting that
can occur when the optimal number of Grover
iterations is unknown. As proved in \cite{Boyer1998}, for an unknown success probability $p>0$,
the BBHT algorithm finds a state in the good
subspace with expected Grover-iteration complexity
\begin{equation}
\mathbb E[N_G]=O(p^{-1/2}).
\end{equation}
Conditioned on success, the output state is
\begin{equation}
|\Psi_{\rm good}\rangle
=
\frac{\Pi O_B|0\rangle}
{\sqrt{\langle0|O_B^\dagger\Pi O_B|0\rangle}}.
\end{equation}

In our algorithm, the search register encodes
$N$ candidate frequencies, and the QSP-based
oracle approximately marks those producing
the desired ESU phase response. In the ideal
marking limit, $p=M/N$, and BBHT identifies
a marked frequency using an expected
$O(\sqrt{N/M})$ oracle queries without knowing
$M$ in advance. This completes the connection
between frequency-selective sensing and
quantum-accelerated frequency search.

\section{Time-dependent structure learning}
\label{proof:time-dependent-st}

We prove the support-recovery guarantee of
Theorem~\ref{thm:time-dependent-st}.
The main difficulty is that periodically varying
Pauli coefficients may average to nearly zero
over a fixed observation window, even when
the corresponding terms are present in the
Hamiltonian. We address this by randomizing
the initial observation times and compensating
for previously learned terms. The proof has
three parts: we show that each unlearned term
is detectable with constant probability,
bound the error of the compensated evolution,
and establish concentration of the Bell-sampling
outcomes.

\subsection{Bell sampling with random initial time}

Consider the Hamiltonian
in Eq.~\eqref{eq:periodic-hamiltonian},
with unknown Pauli support $\mathcal S$.
Let $\mathcal S_0\subseteq\mathcal S$ be the
previously learned support and define
$\mathcal S_*=\mathcal S\setminus\mathcal S_0$.
We assume
\begin{equation}
|\mathcal S_*|\le m_{\max},
\qquad
\max\{|B_s|,|C_s|\}\ge a_{\min}>0
\end{equation}
for every $s\in\mathcal S_*$, where
$m_{\max}\ge1$ and $a_{\min}$ are known.
Every nonzero modulation frequency satisfies
$\omega_s\in[\omega_{\min},\omega_{\max}]$,
with $\omega_{\min}>0$.

Let $\widehat H_{\rm dom}(u)$ be a fixed,
continuously differentiable Hermitian
estimate supported on $\mathcal S_0$.
The effective residual Hamiltonian is
\begin{equation}
\widetilde H_{\rm res}(u)
=
H(u)-\widehat H_{\rm dom}(u).
\end{equation}
For an observation-window duration $t>0$
and an observation-time range
$[0,T_{\rm obs}]$, define
$\mathcal I=[0,T_{\rm obs}+t]$.
We introduce the bounds
\begin{align}
M_{\rm res}
=
\sup_{u\in\mathcal I}
\|\widetilde H_{\rm res}(u)\|,\qquad
L_{\rm dom}
=
\sup_{u\in\mathcal I}
\|\widehat H_{\rm dom}'(u)\|,\qquad
K_{\rm com}
&=
\sup_{\substack{u,v\in\mathcal I\\
|u-v|\le t/r}}
\|[\widehat H_{\rm dom}(u),
\widetilde H_{\rm res}(v)]\|,
\end{align}
where $r$ is the number of compensation
intervals per observation window and
$\|\cdot\|$ denotes the operator norm.
Set
\begin{equation}
c_T
=
M_{\rm res}^2
+
\frac{L_{\rm dom}+K_{\rm com}}{r}.
\end{equation}
The quantity $c_T$ controls the
short-time approximation error.

Assume ideal control and phase-synchronized
access to the driven evolution. Choose
$t$, $r$, and $T_{\rm obs}$ such that
\begin{equation}
T_{\rm obs}\ge\frac{2\pi}{\omega_{\min}},
\qquad
\omega_{\max}t\le1,
\qquad
c_Tt\le\frac{a_{\min}}{32}.
\label{eq:td-learning-conditions}
\end{equation}

For a prescribed failure probability
$\delta\in(0,1)$, choose
\begin{equation}
L=
\left\lceil
6\log\frac{2m_{\max}}{\delta}
\right\rceil
\end{equation}
independent initial times
$\tau_j\sim\mathrm{Unif}[0,T_{\rm obs}]$.
For each window $[\tau_j,\tau_j+t]$,
implement the compensated evolution
\begin{equation}
V_j
=
\overleftarrow{\prod}_{\ell=0}^{r-1}
\left[
e^{\rmi\widehat H_{\rm dom}(\tau_{j,\ell})t/r}
U(\tau_{j,\ell+1},\tau_{j,\ell})
\right],
\end{equation}
where
$\tau_{j,\ell}=\tau_j+\ell t/r$ and
later-time factors appear to the left.

Define the detection scale
$\mu_{\rm th}=a_{\min}/4$.
For each window, perform $N$ independent
Bell samples, where
\begin{equation}
N\ge
\left\lceil
\frac{49}{72}
\frac{256}{\mu_{\rm th}^2t^2}
\left(
2n\log2+\log\frac{2L}{\delta}
\right)
\right\rceil.
\label{eq:td-sample-condition}
\end{equation}
Let $N_{j,s}$ denote the number of
occurrences of Pauli label $s$ in window
$j$. The estimator is
\begin{equation}
\widehat{\mathcal S}
=
\mathcal S_0
\cup
\bigcup_{j=1}^{L}
\left\{
s\in\mathcal R:
\frac{N_{j,s}}{N}
\ge
\frac{37}{256}\mu_{\rm th}^2t^2
\right\},
\end{equation}
where
$\mathcal R=\mathbb F_2^{2n}
\setminus(\mathcal S_0\cup\{0\})$
is the set of candidate labels.

We now show that these choices guarantee
$\Pr[\widehat{\mathcal S}=\mathcal S]\ge1-\delta$.

\begin{proof}
\emph{Step 1: Visibility in random windows.}
For each $s\in\mathcal S_*$, write
\begin{equation}
\mu_s(u)=B_s+C_s\cos(\omega_su),
\qquad
A_s=\max\{|B_s|,|C_s|\},
\end{equation}
and define its window-averaged coefficient
\begin{equation}
\overline\mu_s(\tau,t)
=
\frac1t\int_\tau^{\tau+t}\mu_s(u)\,du.
\end{equation}
For $C_s\neq0$, direct integration gives
\begin{equation}
\overline\mu_s(\tau,t)
=
B_s+
E_s\cos[\omega_s(\tau+t/2)],
\end{equation}
where
\begin{equation}
E_s=
C_s\operatorname{sinc}(\omega_st/2),
\qquad
\operatorname{sinc}(x)=\frac{\sin x}{x}.
\end{equation}
Since $\omega_st\le1$, we have
$|E_s|\ge|C_s|/2$ and hence
\begin{equation}
\max\{|B_s|,|E_s|\}\ge A_s/2.
\end{equation}
Over one complete modulation period,
the event that
$|\cos[\omega_s(\tau+t/2)]|\ge1/2$
and its contribution has the same sign
as $B_s$ occurs with probability at least
$1/3$. On this event,
\begin{equation}
|\overline\mu_s(\tau,t)|
\ge\frac{A_s}{4}.
\end{equation}
If either contribution vanishes, the
same lower bound holds on an event
of at least this probability.

Because
$T_{\rm obs}\ge2\pi/\omega_{\min}$,
complete modulation periods occupy at
least half of the observation-time range.
For $C_s=0$, the averaged coefficient
is constant. Consequently, every
$s\in\mathcal S_*$ satisfies
\begin{equation}
\Pr_\tau\left[
|\overline\mu_s(\tau,t)|
\ge\mu_{\rm th}
\right]\ge\frac16.
\label{eq:random_window_visibility}
\end{equation}

Let $\mathcal G_j$ denote the set of
unlearned terms satisfying
$|\overline\mu_s(\tau_j,t)|
\ge\mu_{\rm th}$ in window $j$.
Independence of the initial times
and a union bound give
\begin{equation}
\begin{aligned}
\Pr\left[
\bigcup_{j=1}^{L}\mathcal G_j
\ne\mathcal S_*
\right]
\le
m_{\max}\left(\frac56\right)^L\le\frac{\delta}{2}.
\end{aligned}
\label{eq:window_coverage}
\end{equation}
Thus, with probability at least
$1-\delta/2$, every unlearned term
is detectable in at least one window.

\medskip
\noindent
\emph{Step 2: Compensated evolution error.}
Let $U_{\rm dom}$ and $U_{\rm res}$
denote the exact propagators generated
by $\widehat H_{\rm dom}$ and
$\widetilde H_{\rm res}$, respectively.

On a subinterval of duration
$\Delta=t/r$, Duhamel's formula
and the commutator bound imply
\begin{equation}
\|U-U_{\rm dom}U_{\rm res}\|
\le\frac12K_{\rm com}\Delta^2,
\end{equation}
where all propagators are evaluated
on the same subinterval.
Replacing $U_{\rm dom}$ by its
frozen-Hamiltonian approximation
introduces an additional error
at most $L_{\rm dom}\Delta^2/2$.
Telescoping over the $r$ subintervals
therefore yields
\begin{equation}
\|V_j-U_{\rm res}(\tau_j+t,\tau_j)\|
\le
\frac{L_{\rm dom}+K_{\rm com}}{2r}t^2.
\label{eq:td_trotter_error}
\end{equation}

The first-order Dyson expansion of
$U_{\rm res}$ has a remainder bounded by
$M_{\rm res}^2t^2/2$. Combining the
two bounds gives
\begin{equation}
V_j
=
I-\rmi\int_{\tau_j}^{\tau_j+t}
\widetilde H_{\rm res}(u)\,du+E_j,
\end{equation}
with
\begin{equation}
\|E_j\|
\le\frac12c_Tt^2
\le\frac{\mu_{\rm th}t}{16}.
\label{eq:td_amplitude_error}
\end{equation}

The difference between the true and
estimated dominant Hamiltonians is
supported on $\mathcal S_0$.
Hence, for every candidate label
$s\in\mathcal R$, the first-order
Pauli coefficient of
$\widetilde H_{\rm res}$ equals
$\mu_s(u)$ if $s\in\mathcal S_*$,
and vanishes otherwise.

Let $d=2^n$ be the Hilbert-space
dimension and define
\begin{equation}
\alpha_{j,s}
=
\frac1d\operatorname{Tr}(P_sV_j).
\end{equation}
Pauli orthogonality then gives
\begin{equation}
\left|
\alpha_{j,s}
+\rmi t\overline\mu_s(\tau_j,t)
\right|
\le\frac{\mu_{\rm th}t}{16},
\label{eq:td_pauli_amplitude}
\end{equation}
where $\overline\mu_s=0$ for
$s\in\mathcal R\setminus\mathcal S_*$.
Thus, the compensated evolution
preserves the first-order signal
of every unlearned term while
keeping spurious Pauli amplitudes
small.

\medskip
\noindent
\emph{Step 3: Bell-sampling concentration.}
Define
\begin{equation}
q=\frac{\mu_{\rm th}^2t^2}{256},
\qquad
p_{j,s}=|\alpha_{j,s}|^2,
\end{equation}
where $p_{j,s}$ is the Bell-sampling
probability of label $s$ in window $j$. For every $s\in\mathcal G_j$,
Eq.~\eqref{eq:td_pauli_amplitude}
implies $p_{j,s}\ge225q\ge49q$.
For every absent candidate
$s\in\mathcal R\setminus\mathcal S_*$,
the same bound gives
$p_{j,s}\le q\le25q$.

Conditional on the initial times,
$N_{j,s}$ follows a binomial distribution
with parameters $N$ and $p_{j,s}$.
Standard Chernoff and Bernstein bounds
therefore yield
\begin{align}
\Pr[N_{j,s}<37qN\mid\tau_j]
&\le e^{-72qN/49},
\qquad s\in\mathcal G_j,\\
\Pr[N_{j,s}\ge37qN\mid\tau_j]
&\le e^{-72qN/49},
\qquad s\in\mathcal R\setminus\mathcal S_*.
\end{align}
In the second inequality, we use
the conservative bound $p_{j,s}\le25q$.

Let $\widehat{\mathcal S}^{(j)}$
be the set of candidate labels
whose empirical frequencies exceed
the threshold $37q$ in window $j$.
Since there are fewer than $4^n$
candidate labels, a union bound gives
\begin{equation}
\begin{aligned}
\Pr\big[
\mathcal G_j\not\subseteq
\widehat{\mathcal S}^{(j)}
\ \text{or}\
\widehat{\mathcal S}^{(j)}
\not\subseteq\mathcal S_*
\,\big|\,\tau_j
\big]
\le4^ne^{-72qN/49}.
\end{aligned}
\end{equation}
By Eq.~\eqref{eq:td-sample-condition},
the right-hand side is at most
$\delta/(2L)$.
Averaging over the initial times
and applying a union bound across
all windows, we obtain
\begin{equation}
\Pr\left[
\mathcal G_j\subseteq
\widehat{\mathcal S}^{(j)}
\subseteq\mathcal S_*
\ \text{for all }j
\right]\ge1-\frac{\delta}{2}.
\label{eq:tE_sampling_success}
\end{equation}

Finally, combining
Eqs.~\eqref{eq:window_coverage}
and~\eqref{eq:tE_sampling_success},
with probability at least $1-\delta$,
\begin{equation}
\mathcal S_*
=
\bigcup_{j=1}^{L}\mathcal G_j
\subseteq
\bigcup_{j=1}^{L}\widehat{\mathcal S}^{(j)}
\subseteq\mathcal S_*.
\end{equation}
Therefore
$\widehat{\mathcal S}
=\mathcal S_0\cup\mathcal S_*
=\mathcal S$, proving the theorem.
\end{proof}

\subsection{Hierarchical support recovery with imperfect
parameter compensation}
\label{proof:hierarchical-support-recovery}

We establish the support-recovery guarantee for the
hierarchical procedure presented in
Algorithm~\ref{alg:hierarchical-structure}.
Unlike single-stage support recovery, the hierarchical
procedure only requires identifying terms above the
current detection scale at each stage.

Consider the Hamiltonian in
Eq.~\eqref{eq:periodic-hamiltonian}, with unknown support
$\mathcal S$ satisfying $|\mathcal S|\le m_{\max}$.
Suppose that
\begin{equation}
    a_{\min}\le
    A_s\coloneqq\max\{|B_s|,|C_s|\}
    \le a_{\max},
    \qquad s\in\mathcal S.
\end{equation}
Define
\begin{equation}
    J=
    \left\lceil
        \log_2\frac{a_{\max}}{a_{\min}}
    \right\rceil,
    \qquad
    a_j=\max\{a_{\min},2^{-j}a_{\max}\},
\end{equation}
for $j=0,\ldots,J$, and initialize
$\mathcal S_0=\varnothing$.
At each stage, define the detection threshold and
failure-probability budget as
\begin{equation}
    \mu_j=\frac{a_j}{4},
    \qquad
    \delta_j=\frac{\delta}{2(J+1)}.
\end{equation}
At stage $j$, let
\begin{equation}
    H_{\rm dom}^{(j)}(u)
    =
    \sum_{s\in\mathcal S_j}
    [B_s+C_s\cos(\omega_s u)]P_s
\end{equation}
denote the dominant Hamiltonian associated with the
previously identified support, conditional on
$\mathcal S_j\subseteq\mathcal S$.
Let $\widehat H_{\rm dom}^{(j)}(u)$ be its
continuously differentiable estimate, supported on
$\mathcal S_j$.

Conditional on the success of all preceding stages,
we assume that the parameter estimation procedure
satisfies
\begin{equation}
    \sup_{u\in\mathcal I_j}
    \left\|
        H_{\rm dom}^{(j)}(u)
        -
        \widehat H_{\rm dom}^{(j)}(u)
    \right\|
    \le\eta_j
    \label{eq:hierarchical-compensation-error}
\end{equation}
with probability at least $1-\delta_j$, where
\begin{equation}
    \mathcal I_j=[0,T_{\rm obs}+t_j].
\end{equation}
Here $\eta_j$ is a prescribed compensation accuracy.
At the initial stage, we set
$\widehat H_{\rm dom}^{(0)}=0$ and $\eta_0=0$.

Define
\begin{equation}
    b_j=
    \begin{cases}
        a_{\max}, & j=0,\\
        a_{j-1}, & j\ge1,
    \end{cases}
    \qquad
    M_j=2m_{\max}b_j+\eta_j.
\end{equation}
Let $D_j$ and $G_j$ be known bounds satisfying
\begin{align}
    \sup_{u\in\mathcal I_j}
    \|\partial_u\widehat H_{\rm dom}^{(j)}(u)\|
    \le D_j,\qquad
    \sup_{u\in\mathcal I_j}
    \|\widehat H_{\rm dom}^{(j)}(u)\|
    \le G_j.
\end{align}
Assume ideal control and phase-synchronized access
to the driven evolution.
Choose the observation-time range such that
\begin{equation}
    T_{\rm obs}\ge\frac{2\pi}{\omega_{\min}}.
\end{equation}
At each stage, choose the interrogation time $t_j>0$
and the number of compensation intervals $r_j\ge1$
such that
\begin{equation}
    \omega_{\max}t_j\le1,\qquad t_j\left(
        M_j^2+
        \frac{D_j+2G_jM_j}{r_j}
    \right)
    \le\frac{a_j}{32}.
    \label{eq:hierarchical-short-time-condition}
\end{equation}
These conditions ensure that the higher-order
contributions to the compensated evolution remain
sufficiently small relative to the detection scale.

At stage $j$, independently sample
\begin{equation}
    L_j=
    \left\lceil
        6\log\frac{2m_{\max}}{\delta_j}
    \right\rceil
\end{equation}
initial observation times uniformly from
$[0,T_{\rm obs}]$.
For each observation window, perform $N_j$ independent
Bell-sampling experiments using the compensated
evolution in Eq.~\eqref{eq:time_dependent_compensation},
where
\begin{equation}
    N_j\ge
    \left\lceil
        \frac{49}{72}
        \frac{256}{\mu_j^2t_j^2}
        \left(
            2n\log2+\log\frac{2L_j}{\delta_j}
        \right)
    \right\rceil.
    \label{eq:hierarchical-sample-condition}
\end{equation}
Let $N_{j,\ell,s}$ denote the number of occurrences
of Pauli label $s$ in observation window $\ell$
of stage $j$.

The set of newly identified terms is
\begin{equation}
    \begin{aligned}
        \Delta\mathcal S_j
        ={}&
        \bigcup_{\ell=1}^{L_j}
        \Bigg\{
            s\notin\mathcal S_j\cup\{0\}:
            \frac{N_{j,\ell,s}}{N_j}
            \ge\frac{37}{256}\mu_j^2t_j^2
        \Bigg\}.
    \end{aligned}
\end{equation}
The estimated support is subsequently updated as
\begin{equation}
    \mathcal S_{j+1}
    =
    \mathcal S_j\cup\Delta\mathcal S_j.
\end{equation}

\begin{theorem}[Hierarchical support recovery with imperfect
parameter compensation]
\label{thm:hierarchical-support-recovery}
Under the conditions specified above, with probability
at least $1-\delta$, every detection stage satisfies
\begin{equation}
    \begin{aligned}
        \{s\in\mathcal S\setminus\mathcal S_j:
        A_s\ge a_j\}
        \subseteq\Delta\mathcal S_j\subseteq\mathcal S\setminus\mathcal S_j.
    \end{aligned}
    \label{eq:hierarchical-stage-guarantee}
\end{equation}
Consequently, the hierarchical procedure recovers
the complete support,
\begin{equation}
    \widehat{\mathcal S}
    =
    \mathcal S_{J+1}
    =
    \mathcal S,
\end{equation}
using
    $\sum_{j=0}^{J}L_jN_j$
Bell samples and
    $\sum_{j=0}^{J}r_jL_jN_j$
driven evolution segments, excluding the resources
required for intermediate parameter estimation and
compensation operations.
\end{theorem}

\begin{proof}

We prove the result by induction over the detection stages.
Define the event $\mathcal E_j$ that
    $\mathcal S_j\subseteq\mathcal S$
and, for $j\ge1$,
\begin{equation}
    \{s\in\mathcal S:A_s\ge a_{j-1}\}
    \subseteq\mathcal S_j.
    \label{eq:hierarchical-induction-hypothesis}
\end{equation}
The initialization $\mathcal S_0=\varnothing$
satisfies $\mathcal E_0$ with probability one.

\medskip
\noindent
\emph{Step 1: Bound the effective residual Hamiltonian.} Suppose that all preceding stages have succeeded.
At stage $j$, decompose the Hamiltonian as
\begin{equation}
    H(u)
    =
    H_{\rm dom}^{(j)}(u)
    +
    H_{\rm res}^{(j)}(u),
\end{equation}
where
\begin{equation}
    H_{\rm res}^{(j)}(u)
    =
    \sum_{s\in\mathcal S\setminus\mathcal S_j}
    [B_s+C_s\cos(\omega_s u)]P_s.
\end{equation}

By the induction hypothesis, every remaining unlearned
term satisfies $A_s\le b_j$.
Since $\|P_s\|=1$, it follows that
\begin{align}
    \|H_{\rm res}^{(j)}(u)\|
    &\le
    \sum_{s\in\mathcal S\setminus\mathcal S_j}
    (|B_s|+|C_s|)\\
    &\le 2m_{\max}b_j.
\end{align}

The compensated evolution approximates the evolution
generated by
\begin{equation}
    \widetilde H_{\rm res}^{(j)}(u)
    =
    H(u)-\widehat H_{\rm dom}^{(j)}(u).
\end{equation}
Equivalently,
\begin{equation}
    \widetilde H_{\rm res}^{(j)}(u)
    =
    H_{\rm res}^{(j)}(u)+E_{\rm dom}^{(j)}(u),
\end{equation}
where
\begin{equation}
    E_{\rm dom}^{(j)}(u)
    =
    H_{\rm dom}^{(j)}(u)
    -
    \widehat H_{\rm dom}^{(j)}(u).
\end{equation}

Conditional on successful parameter estimation,
Eq.~\eqref{eq:hierarchical-compensation-error}
implies
\begin{equation}
    \sup_u
    \|\widetilde H_{\rm res}^{(j)}(u)\|
    \le
    2m_{\max}b_j+\eta_j
    =
    M_j.
    \label{eq:hierarchical-residual-bound}
\end{equation}

Furthermore, using $\|[A,B]\|\le2\|A\|\|B\|$,
we obtain
\begin{equation}
    \left\|
    \left[
        \widehat H_{\rm dom}^{(j)}(u),
        \widetilde H_{\rm res}^{(j)}(v)
    \right]
    \right\|
    \le2G_jM_j.
\end{equation}
Consequently, the short-time error constant introduced
in Appendix~\ref{proof:time-dependent-st}
is bounded by
\begin{equation}
    c_{T,j}
    \le
    M_j^2+
    \frac{D_j+2G_jM_j}{r_j}.
\end{equation}
Equation~\eqref{eq:hierarchical-short-time-condition}
therefore guarantees
\begin{equation}
    c_{T,j}t_j
    \le
    \frac{a_j}{32}.
\end{equation}

\medskip
\noindent
\emph{Step 2: Detection of sufficiently strong terms.} Define the set of unlearned terms above the current
detection scale by
\begin{equation}
    \mathcal T_j
    =
    \{s\in\mathcal S\setminus\mathcal S_j:
    A_s\ge a_j\}.
\end{equation}

For an observation window starting at $\tau$, define
\begin{equation}
    \overline\mu_s(\tau,t_j)
    =
    \frac{1}{t_j}
    \int_\tau^{\tau+t_j}
    [B_s+C_s\cos(\omega_s u)]\,du.
\end{equation}

The visibility argument in
Appendix~\ref{proof:time-dependent-st},
with $a_{\min}$ replaced by $a_j$, gives
\begin{equation}
    \Pr_{\tau}
    \left[
        |\overline\mu_s(\tau,t_j)|
        \ge\mu_j
    \right]
    \ge\frac16,
    \qquad s\in\mathcal T_j.
\end{equation}
Here $\tau$ is uniformly distributed over
$[0,T_{\rm obs}]$.

Since $|\mathcal T_j|\le m_{\max}$, a union bound
over all sufficiently strong unlearned terms gives
\begin{align}
    &\Pr\left[
        \exists s\in\mathcal T_j:
        \max_{1\le\ell\le L_j}
        |\overline\mu_s(\tau_{j,\ell},t_j)|
        <\mu_j
    \right]\le
    m_{\max}\left(\frac56\right)^{L_j}\le
    m_{\max}e^{-L_j/6}
    \le\frac{\delta_j}{2}.
\end{align}

Thus, with probability at least $1-\delta_j/2$,
every term in $\mathcal T_j$ is visible in at least
one observation window.

\medskip
\noindent
\emph{Step 3: Absence of false positives.} Because both $H_{\rm dom}^{(j)}$ and
$\widehat H_{\rm dom}^{(j)}$ are supported on
$\mathcal S_j$, their difference has no Pauli
component outside $\mathcal S_j$. Consequently, for any candidate label
\begin{equation}
    s\in
    \mathbb F_2^{2n}
    \setminus(\mathcal S_j\cup\{0\}),
\end{equation}
the first-order Pauli coefficient of
$\widetilde H_{\rm res}^{(j)}(u)$ is equal to
the original coefficient $\mu_s(u)$ if
$s\in\mathcal S$, and vanishes otherwise.

Let
\begin{equation}
    \alpha_{j,\ell,s}
    =
    \frac{1}{d}
    \operatorname{Tr}
    (P_sV_{\tau_{j,\ell},t_j,r_j}),
    \qquad d=2^n.
\end{equation}
Applying the short-time approximation bound in
Appendix~\ref{proof:time-dependent-st}, we obtain
\begin{equation}
    \left|
        \alpha_{j,\ell,s}
        +
        \rmi t_j
        \overline\mu_s(\tau_{j,\ell},t_j)
    \right|
    \le
    \frac{\mu_jt_j}{16},
    \label{eq:hierarchical-amplitude-bound}
\end{equation}
where $\overline\mu_s=0$ for absent Pauli labels.

Define
    $q_j=\mu_j^2t_j^2/256$.
If $s$ is visible in observation window $\ell$,
Eq.~\eqref{eq:hierarchical-amplitude-bound}
implies
\begin{equation}
    p_{j,\ell,s}
    =
    |\alpha_{j,\ell,s}|^2
    \ge225q_j.
\end{equation}
For an absent Pauli label $s\notin\mathcal S$,
we instead have $p_{j,\ell,s}\le q_j$. The concentration argument in
Appendix~\ref{proof:time-dependent-st},
together with
Eq.~\eqref{eq:hierarchical-sample-condition},
therefore guarantees that, with probability at least
$1-\delta_j/2$, every visible candidate passes
the empirical threshold in its corresponding
observation window, while no absent Pauli label
passes the threshold in any observation window.

Combining this event with the visibility event
established in Step 2, we obtain
\begin{equation}
    \Pr\left[
        \mathcal T_j
        \subseteq\Delta\mathcal S_j
        \subseteq\mathcal S\setminus\mathcal S_j
    \right]
    \ge1-\delta_j,
    \label{eq:hierarchical-conditional-success}
\end{equation}
conditional on the success of all preceding stages
and the compensation estimate at the current stage.

\medskip
\noindent
\emph{Step 4: Induction and total failure probability.} By construction,
\begin{equation}
    \mathcal S_{j+1}
    =
    \mathcal S_j\cup\Delta\mathcal S_j.
\end{equation}
On the event in
Eq.~\eqref{eq:hierarchical-conditional-success},
we have
    $\mathcal S_{j+1}\subseteq\mathcal S$,
and
\begin{equation}
    \{s\in\mathcal S:A_s\ge a_j\}
    \subseteq\mathcal S_{j+1}.
\end{equation}
Hence the induction hypothesis holds at the
next stage.

At each stage, the conditional failure probability
associated with parameter compensation is at most
$\delta_j$, and the conditional failure probability
associated with Bell sampling is at most $\delta_j$.
Summing the probabilities of the first failure over
all stages gives
\begin{equation}
    \Pr[\text{any stage fails}]
    \le
    \sum_{j=0}^{J}2\delta_j
    =
    \delta.
\end{equation}

Finally, since $a_J=a_{\min}$ and every supported
term satisfies $A_s\ge a_{\min}$, we obtain
\begin{equation}
    \mathcal S
    \subseteq\mathcal S_{J+1}
    \subseteq\mathcal S
\end{equation}
whenever all stages succeed. Therefore,
\begin{equation}
    \Pr[
        \widehat{\mathcal S}=\mathcal S
    ]
    \ge1-\delta.
\end{equation}

The resource counts follow by summing the number
of Bell samples and driven evolution segments over
all detection stages.
\end{proof}

\section{Time-dependent Hamiltonian reshaping}
\label{proof:time-dependent-reshaping}

After identifying the Pauli support of the Hamiltonian,
the next step is to isolate individual Pauli terms for
parameter estimation. In particular, the Ramsey-based
estimation and frequency-learning procedures require
access to the time-dependent coefficient $\mu_s(\tau)$
of a target Pauli operator $P_s$.
Hamiltonian reshaping provides this access by suppressing
the remaining Pauli terms while preserving the temporal
dependence of $\mu_s(\tau)$.

The key observation is that reshaping reproduces the
target Hamiltonian at the level of the averaged
infinitesimal generator. Consequently, the first-order
contributions to the evolution agree exactly, and the
approximation error arises only at second order in
the duration of each reshaping interval.

\begin{proof}[Proof of
Theorem~\ref{theorem:time-dependent-reshaping}]
Let $\delta t=t/L$ and
$I_l=[(l-1)\delta t,l\delta t]$ denote the $l$th
evolution interval. The target Hamiltonian is
\begin{equation}
    H_s(\tau)=\mu_s(\tau)P_s,
\end{equation}
and its propagator on $I_l$ is
\begin{equation}
    U_{s,l}
    =
    \exp\left[
    -\rmi P_s\int_{I_l}\mu_s(\tau)\,d\tau
    \right].
\end{equation}
The time-ordering symbol is unnecessary here because
$H_s(\tau)$ commutes with itself at different times.

Let $Q_1,\ldots,Q_M$ be the Hermitian unitary
reshaping operators, satisfying
\begin{equation}
    \frac{1}{M}\sum_{j=1}^{M}
    Q_j H(\tau)Q_j
    =
    H_s(\tau)
    \label{eq:reshaping-identity-proof}
\end{equation}
for every $\tau\in[0,t]$.
We assume that
$\|H(\tau)\|\leq\Gamma$ uniformly in time.
Equation~\eqref{eq:reshaping-identity-proof}
also implies $\|H_s(\tau)\|\leq\Gamma$.

For a Hamiltonian $K(\tau)$, define its
Liouvillian generator by
\begin{equation}
    \mathscr L_{K(\tau)}(\rho)
    =
    -\rmi[K(\tau),\rho].
\end{equation}
Its diamond norm satisfies
\begin{equation}
    \|\mathscr L_{K(\tau)}\|_\diamond
    \leq 2\|K(\tau)\|.
\end{equation}

Let $\mathcal E_K^{(l)}$ denote the quantum channel
generated by $K(\tau)$ on $I_l$.
Expanding its integral evolution equation to first
order gives
\begin{equation}
    \mathcal E_K^{(l)}
    =
    \mathcal I
    +
    \int_{I_l}\mathscr L_{K(\tau)}\,d\tau
    +
    \mathcal E_{K,\mathrm{rem}}^{(l)},
    \label{eq:channel-first-order-expansion}
\end{equation}
where $\mathcal I$ is the identity channel.
If $\|K(\tau)\|\leq\Gamma$, the remainder obeys
\begin{equation}
\begin{aligned}
    \|\mathcal E_{K,\mathrm{rem}}^{(l)}\|_\diamond
    \leq
    (2\Gamma)^2
    \int_{I_l}d\tau
    \int_{(l-1)\delta t}^{\tau}d\sigma=2\Gamma^2\delta t^2.
\end{aligned}
    \label{eq:channel-remainder-bound}
\end{equation}
Here we used the fact that intermediate unitary
evolution channels are CPTP and therefore have
diamond norm one.

We now apply this expansion to the reshaped evolution.
Let
\begin{equation}
    U_l
    =
    \mathcal T\exp\left[
    -\rmi\int_{I_l}H(\tau)\,d\tau
    \right]
\end{equation}
be the original propagator, where $\mathcal T$
denotes time ordering. The randomized reshaping
channel is
\begin{equation}
    \mathcal R_l(\rho)
    =
    \frac{1}{M}\sum_{j=1}^{M}
    Q_jU_lQ_j\,\rho\,Q_jU_l^\dagger Q_j.
\end{equation}
Each term is generated by the conjugated Hamiltonian
$Q_jH(\tau)Q_j$.

By the linearity of the commutator and
Eq.~\eqref{eq:reshaping-identity-proof},
\begin{equation}
\begin{aligned}
    \frac{1}{M}\sum_{j=1}^{M}
    \mathscr L_{Q_jH(\tau)Q_j}
    =
    \mathscr L_{\frac{1}{M}
    \sum_{j=1}^{M}Q_jH(\tau)Q_j}=\mathscr L_{H_s(\tau)}.
\end{aligned}
\end{equation}
Thus, the first-order terms of the averaged
reshaped channel and the ideal target channel $\mathcal U_s^{(l)}(\rho)
    =
    U_{s,l}\rho U_{s,l}^\dagger$
coincide exactly. Applying Eq.~\eqref{eq:channel-remainder-bound}
to both channels therefore yields
\begin{equation}
\begin{aligned}
    \|\mathcal R_l-\mathcal U_s^{(l)}\|_\diamond
    \leq
    \frac{1}{M}\sum_{j=1}^{M}
    \|\mathcal E_{Q_jHQ_j,\mathrm{rem}}^{(l)}
    \|_\diamond+
    \|\mathcal E_{H_s,\mathrm{rem}}^{(l)}
    \|_\diamond\leq 4\Gamma^2\delta t^2.
\end{aligned}
    \label{eq:single-step-reshaping}
\end{equation}

Finally, $\mathcal C_1$ and $\mathcal C_2$ are the
compositions of the $L$ ideal and randomized
reshaping channels, respectively.
The telescoping inequality, together with the
unit diamond norm of CPTP channels, gives
\begin{equation}
\begin{aligned}
    \|\mathcal C_1-\mathcal C_2\|_\diamond
    \leq
    \sum_{l=1}^{L}
    \|\mathcal U_s^{(l)}-\mathcal R_l\|_\diamond\leq 4L\Gamma^2\delta t^2=\frac{4\Gamma^2t^2}{L}.
\end{aligned}
    \label{eq:time-dependent-reshaping-final}
\end{equation}
Hence, the reshaping error decreases as
$O(\Gamma^2t^2/L)$, completing the proof.
\end{proof}

The bound shows that time-dependent Hamiltonian
reshaping converges to the desired single-term
evolution as the number of reshaping intervals
increases. Importantly, the cancellation condition
holds pointwise in time, so the target modulation
$\mu_s(\tau)$ is retained rather than replaced by
its time average. This property enables the
subsequent parameter-estimation procedures to
probe the original time-dependent signal.

\section{Short-time estimation of \texorpdfstring{$B_s$}{Bs} and \texorpdfstring{$C_s$}{Cs}}
\label{app:short_time}

In this appendix, we provide details for \sref{sec:preliminary-estimation} in the main text. Start with the isolated Hamiltonian
\begin{equation}
H_{\rm eff}(t)=[B+C\cos(\omega t)]P.
\end{equation}
The accumulated phase and the Ramsey phase are, respectively,
\begin{equation}
\theta(t)=Bt+\frac{C}{\omega}\sin(\omega t),
\qquad \phi(t)=2\theta(t).
\label{eq:prelim-phase}
\end{equation}
We first estimate $D\coloneqq B+C$ by short-time Richardson
extrapolation, then estimate $B$ using multiscale Ramsey
measurements. Their difference yields an estimate of $C$.
The results are combined in
Theorem~\ref{thm:preliminary-estimation-app} below.

\begin{lemma}[Richardson approximation of $D=B+C$]
\label{lem:hatSR}
Let $|C|\le C_{\max}$ and $0<\omega\le\omega_{\max}$.
Define the ideal phase-rate and Richardson estimator by
\begin{equation}
D_0(u)\coloneqq\frac{\theta(u)}{u},\qquad
D_R^{\rm id}(t)\coloneqq
\frac{4D_0(t/2)-D_0(t)}{3}.
\end{equation}
Then
\begin{equation}
D_R^{\rm id}(t)
=D-\frac{C\omega^4t^4}{480}
+O(C\omega^6t^6),
\label{eq:richardson-expansion-app}
\end{equation}
and, for every $t>0$,
\begin{equation}
|D_R^{\rm id}(t)-D|
\le\frac{C_{\max}\omega_{\max}^4t^4}{288}.
\label{eq:richardson-bias-app}
\end{equation}
\end{lemma}

\begin{proof}
Writing $x=\omega u$ gives
\begin{equation}
D_0(u)=B+C\sinc(\omega u)
=D-\frac{C\omega^2u^2}{6}
+\frac{C\omega^4u^4}{120}
+O(C\omega^6u^6).
\end{equation}
Substitution into $D_R^{\rm id}$ cancels the quadratic
term and yields Eq.~\eqref{eq:richardson-expansion-app}.
For a uniform bound, write
\begin{equation}
\sinc x=1-\frac{x^2}{6}+r_4(x),\qquad
|r_4(x)|\le\frac{|x|^4}{120},
\end{equation}
where the bound follows from Taylor's theorem for
$\sin x$. Hence
\begin{align}
|D_R^{\rm id}(t)-D|
\le\frac{|C|}{3}
\left[4\frac{(\omega t/2)^4}{120}
+\frac{(\omega t)^4}{120}\right]\le\frac{C_{\max}\omega_{\max}^4t^4}{288}.
\end{align}
\end{proof}

\begin{lemma}[Finite-shot estimation of $D$]
\label{lem:short-time-D}
Let $\widehat\phi(t)$ be a Ramsey phase estimate at time 
$t$, with its $2\pi$ ambiguity correctly resolved,
and set
\begin{equation}
\widehat D(t)=\frac{\widehat\phi(t)}{2t},\qquad
\widehat D_R(t)=\frac{4\widehat D(t/2)-\widehat D(t)}3.
\end{equation}
Suppose, with probability at least $1-\delta_D$,
\begin{equation}
|\widehat\phi(t)-\phi(t)|\le\epsilon_\phi.
\end{equation}
On this event,
\begin{equation}
|\widehat D_R(t)-D|
\le\frac{C_{\max}\omega_{\max}^4t^4}{288}
+\frac{3\epsilon_\phi}{2t}.
\label{eq:D-finite-shot-error}
\end{equation}
In particular, the sufficient conditions
\begin{equation}
t\le\left(\frac{144\epsilon_D}{C_{\max}\omega_{\max}^4}\right)^{1/4},
\qquad
\epsilon_\phi\le\frac{\epsilon_Dt}{3}
\label{eq:D-accuracy-choice}
\end{equation}
ensure $|\widehat D_R(t)-D|\le\epsilon_D$.
For fixed nonzero parameter bounds and sufficiently
accurate reshaping, the total Hamiltonian evolution
time required by Ramsey sampling obeys
\begin{equation}
T_D^{\rm tot}
=\widetilde O(\epsilon_D^{-9/4}),
\label{eq:D-total-time}
\end{equation}
where the logarithmic dependence on $\delta_D$ is suppressed.
\end{lemma}

\begin{proof}
The ideal estimator is bounded by
Eq.~\eqref{eq:richardson-bias-app}. Since
$\phi(u)=2\theta(u)$, the statistical contribution is at most
\begin{equation}
\frac13\left[
4\frac{\epsilon_\phi}{2(t/2)}
+\frac{\epsilon_\phi}{2t}\right]
=\frac{3\epsilon_\phi}{2t}.
\end{equation}
This proves Eq.~\eqref{eq:D-finite-shot-error};
Eq.~\eqref{eq:D-accuracy-choice} makes each error term
at most $\epsilon_D/2$.

For the resource bound, estimate each Ramsey quadrature
using $R_D$ independent binary outcomes. Hoeffding's
inequality and a union bound show that, with a suitably
allocated reshaping-error budget of order
$O(\epsilon_Dt)$, it suffices to take
\begin{equation}
R_D=O\!\left(
\frac{1}{\epsilon_D^2t^2}
\log\frac1{\delta_D}
\right)
\end{equation}
measurements per quadrature. Two quadratures are
measured at each of the times $t/2$ and $t$, so there
are $4R_D$ evolution experiments and
\begin{equation}
T_D^{\rm tot}
=2R_D(t/2+t)=3R_Dt
=O\!\left(\frac{1}{t\epsilon_D^2}
\log\frac1{\delta_D}\right).
\end{equation}
Taking the largest admissible $t$ in
Eq.~\eqref{eq:D-accuracy-choice} yields
\begin{equation}
T_D^{\rm tot}
=O\!\left(
\frac{C_{\max}^{1/4}\omega_{\max}}{\epsilon_D^{9/4}}
\log\frac1{\delta_D}\right),
\end{equation}
subject to the short-time phase-unwrapping condition.
\end{proof}

We next estimate $B$ from geometrically increasing
interrogation times $t_j=2^jt_0$ for $j=0,\ldots,J$,
with $T_B=2^Jt_0$. Each Ramsey experiment is synchronized
with the drive and starts at the same reference phase.
For each $t_j$, two Ramsey quadratures estimate
$e^{\rmi\phi(t_j)}$, where
\begin{equation}
\phi(t_j)=2Bt_j+\frac{2C}{\omega}\sin(\omega t_j).
\end{equation}

Let $\mathcal E_j$ denote the implemented reshaping
channel at $t_j$, and assume
\begin{equation}
\|\mathcal E_j-\mathcal U_s(t_j)\|_\diamond
\le\epsilon_{{\rm resh},j}.
\end{equation}
For randomized reshaping, this is an ensemble-averaged
channel bound, with independently resampled random pulses
between experiments. Suppose each quadrature is estimated
from $R_B$ independent binary outcomes. With failure
probability at most $\delta_B$, all quadrature errors are
at most
\begin{equation}
\nu\coloneqq
\sqrt{\frac2{R_B}\log\frac{4(J+1)}{\delta_B}}.
\end{equation}
The corresponding complex Ramsey estimates $\widehat z_j$
then satisfy
\begin{equation}
|\widehat z_j-e^{\rmi\phi(t_j)}|
\le q_j\coloneqq\sqrt2(\epsilon_{{\rm resh},j}+\nu).
\end{equation}
When $q_j<1$, their principal phases obey
\begin{equation}
\operatorname{dist}_{2\pi}
(\widehat\phi_j,\phi(t_j))
\le\epsilon_{\phi,j}\coloneqq\arcsin(q_j).
\label{eq:ramsey_phase_error}
\end{equation}
Set
\begin{equation}
\epsilon_\phi\coloneqq\max_j\epsilon_{\phi,j},\qquad
\Delta_B\coloneqq\frac{2C_{\max}}{\omega_{\min}}+\epsilon_\phi.
\label{eq:multiscale-phase-uncertainty}
\end{equation}
Under Eq.~\eqref{eq:weak-modulation-condition},
the phase estimation error $\epsilon_\phi$ can
always be chosen sufficiently small such that
$3\Delta_B<\pi$. The oscillatory term is a bounded nuisance phase, hence
\begin{equation}
\operatorname{dist}_{2\pi}
(\widehat\phi_j,2Bt_j)\le\Delta_B.
\end{equation}
For $\ell\in\mathbb Z$, define the coefficient candidates
\begin{equation}
b_{j,\ell}\coloneqq
\frac{\widehat\phi_j+2\pi\ell}{2t_j}.
\end{equation}
Choose $\widehat B_0$ as the candidate closest to zero
and, for $j\ge1$, choose the candidate closest to
$\widehat B_{j-1}$:
\begin{equation}
\begin{aligned}
\ell_0&\in\underset{\ell\in\mathbb Z}{\arg\min}
|b_{0,\ell}|,\qquad \widehat B_0=b_{0,\ell_0},\\
\ell_j&\in\underset{\ell\in\mathbb Z}{\arg\min}
|b_{j,\ell}-\widehat B_{j-1}|,\qquad
\widehat B_j=b_{j,\ell_j}.
\end{aligned}
\label{eq:multiscale-unwrap}
\end{equation}
Define the final estimate as $\widehat B=\widehat B_J$.

\begin{lemma}[Multiscale Ramsey estimation of $B$]
\label{lem:short-time-B}
Suppose $|B|\le B_{\max}$, $|C|\le C_{\max}$,
and $\omega\ge\omega_{\min}>0$.
Assume the simultaneous phase-error event
in Eq.~\eqref{eq:ramsey_phase_error} holds with
probability at least $1-\delta_B$.
If
\begin{equation}
2B_{\max}t_0+\Delta_B<\pi,
\qquad 3\Delta_B<\pi,
\label{eq:multiscale-unwrap-condition}
\end{equation}
then the estimator in Eq.~\eqref{eq:multiscale-unwrap}
satisfies, simultaneously for every $j=0,\ldots,J$,
\begin{equation}
|\widehat B_j-B|\le\frac{\Delta_B}{2t_j}
\end{equation}
with probability at least $1-\delta_B$. In particular,
\begin{equation}
|\widehat B-B|
\le\frac{\Delta_B}{2T_B}
=\frac1{T_B}\left(
\frac{C_{\max}}{\omega_{\min}}
+\frac{\epsilon_\phi}{2}\right).
\label{eq:multiscale-B-bound}
\end{equation}
For fixed admissible phase and reshaping-error budgets,
accuracy $\epsilon_B$ can be achieved with total
Hamiltonian evolution time
\begin{equation}
T_B^{\rm tot}=\widetilde O(\epsilon_B^{-1}).
\label{eq:multiscale-time-complexity}
\end{equation}
\end{lemma}

\begin{proof}
Condition on the event that all Ramsey phases have
wrapped error at most $\epsilon_\phi$.
For every scale, the bounded oscillatory contribution
ensures the existence of a correct phase branch
$b_j^*$ satisfying
\begin{equation}
|b_j^*-B|\le\frac{\Delta_B}{2t_j}.
\label{eq:correct-branch-bound}
\end{equation}
We show by induction that $\widehat B_j=b_j^*$.
At $j=0$, Eq.~\eqref{eq:correct-branch-bound} and
$2B_{\max}t_0+\Delta_B<\pi$ imply
\begin{equation}
|b_0^*|
\le B_{\max}+\frac{\Delta_B}{2t_0}
<\frac{\pi}{2t_0}.
\end{equation}
As candidate branches are separated by $\pi/t_0$,
the correct one is uniquely closest to zero.

Suppose $\widehat B_{j-1}=b_{j-1}^*$.
Using $t_j=2t_{j-1}$ gives
\begin{equation}
|\widehat B_{j-1}-b_j^*|
\le\frac{\Delta_B}{2t_{j-1}}
+\frac{\Delta_B}{2t_j}
=\frac{3\Delta_B}{2t_j}
<\frac{\pi}{2t_j}.
\end{equation}
Since adjacent branches are separated by $\pi/t_j$,
the algorithm again selects the correct branch.
Induction proves the stated error bound.

For the resource bound, choose
\begin{equation}
J=\max\left\{0,
\left\lceil\log_2\frac{\Delta_B}{2t_0\epsilon_B}
\right\rceil\right\}.
\end{equation}
With fixed admissible $q_j$ and $\Delta_B$,
Hoeffding's bound permits
$R_B=O(\log((J+1)/\delta_B))$ shots per quadrature.
There are $2R_B(J+1)$ experiments and
\begin{align}
T_B^{\rm tot}
=2R_B\sum_{j=0}^{J}t_j =2R_B(2T_B-t_0) < 4R_BT_B
=\widetilde O(\epsilon_B^{-1}).
\end{align}
\end{proof}

A sufficient initialization for $B_{\max}>0$ is
$t_0=\pi/(4B_{\max})$ together with
$\Delta_B<\pi/3$. If $B_{\max}=0$, then $B=0$
is already known. 

Now we can prove \thref{thm:preliminary-estimation}, whose formal version is written as follows.

\begin{theorem}[Preliminary amplitude estimation and modulation identification]
\label{thm:preliminary-estimation-app}
Suppose the amplitudes obey the above known bounds,
and the frequency satisfies
$0<\omega_{\min}\le\omega\le\omega_{\max}$
whenever $C\ne0$. Assume the amplitude promise
\begin{equation}
C=0\quad\text{or}\quad |C|\ge C_{\min}>0,
\label{eq:nonzero-modulation-promise}
\end{equation}
where $C_{\min}$ is known.
Assume that the Ramsey and reshaping errors are
controlled as in Lemmas~\ref{lem:short-time-D}
and \ref{lem:short-time-B}, including the multiscale
phase-unwrapping conditions.

For target errors $\epsilon_D,\epsilon_B>0$, let
$\widehat D=\widehat D_R(t)$,
$\widehat C=\widehat D-\widehat B$, and
$\epsilon_C\coloneqq\epsilon_D+\epsilon_B$.
With probability at least $1-\delta_D-\delta_B$,
\begin{equation}
|\widehat B-B|\le\epsilon_B,
\qquad |\widehat C-C|\le\epsilon_C.
\label{eq:preliminary-amplitude-bounds}
\end{equation}
If additionally $\epsilon_C<C_{\min}/4$, then the rule
\begin{equation}
\begin{cases}
C=0 \Longrightarrow&|\widehat C|<C_{\min}/2,\\
C\ne0 \Longrightarrow&|\widehat C|\ge C_{\min}/2
\end{cases}
\label{eq:modulation-classification}
\end{equation}
is correct on the same event.
For any term declared modulated, define
\begin{equation}
C_-\coloneqq|\widehat C|-\epsilon_C,
\qquad C_+\coloneqq|\widehat C|+\epsilon_C.
\end{equation}
Then
\begin{equation}
0<C_-\le |C|\le C_+<2C_-,
\label{eq:amplitude-promise}
\end{equation}
providing the amplitude interval required by the
quantum frequency-search subroutine.
For fixed parameter bounds and admissible phase-error
budgets, the total Hamiltonian evolution times satisfy
\begin{equation}
T_D^{\rm tot}=\widetilde O(\epsilon_D^{-9/4}),
\qquad T_B^{\rm tot}=\widetilde O(\epsilon_B^{-1}).
\end{equation}
\end{theorem}

\begin{proof}
By Lemmas~\ref{lem:short-time-D} and
\ref{lem:short-time-B}, the $D$ and $B$ estimates
have errors at most $\epsilon_D$ and $\epsilon_B$
except on events of probabilities $\delta_D$ and
$\delta_B$, respectively. A union bound gives their
simultaneous validity with probability at least
$1-\delta_D-\delta_B$. On this event,
\begin{equation}
|\widehat C-C|
=|(\widehat D-D)-(\widehat B-B)|
\le\epsilon_D+\epsilon_B=\epsilon_C.
\end{equation}
If $C=0$, then
$|\widehat C|\le\epsilon_C<C_{\min}/2$.
If $|C|\ge C_{\min}$, then
\begin{equation}
|\widehat C|\ge|C|-\epsilon_C
\ge C_{\min}-\epsilon_C>C_{\min}/2.
\end{equation}
Thus the classification rule is correct.
For a modulated term,
\begin{equation}
|\widehat C|-\epsilon_C
\le|C|\le|\widehat C|+\epsilon_C.
\end{equation}
Moreover,
\begin{equation}
|\widehat C|\ge C_{\min}-\epsilon_C
>3\epsilon_C,
\end{equation}
so $C_->0$ and
\begin{equation}
C_+-2C_-=3\epsilon_C-|\widehat C|<0.
\end{equation}
This proves Eq.~\eqref{eq:amplitude-promise} on
that same event, without additional failure
probability. The resource bounds follow directly
from the two estimation lemmas.
\end{proof}

\section{Coherent ESU construction from randomized reshaping channels}
\label{app:coherent-esu}

Although a randomized reshaping protocol produces an ensemble-averaged
quantum channel rather than a fixed unitary, its error can be controlled
on the joint frequency--system register. This is sufficient for
an end-to-end channel-level analysis of a QSP--BBHT circuit, provided
that independent random reshaping schedules are used for different
oracle invocations. We assume ideal instantaneous Pauli controls, with
all known final Pauli frames corrected coherently.

Let $H(t)=\sum_{s\in\mathcal S}\mu_s(t)P_s$ be a bounded,
piecewise-continuous Hamiltonian on a $d$-dimensional system, with
$\mathcal S$ containing nonidentity Pauli labels, and define
\begin{equation}
\Gamma\coloneqq\sup_{t\in[0,T]}\|H(t)\|<\infty.
\end{equation}
Assume that a distribution $\nu$ over Hermitian Pauli operators $Q$
satisfies
\begin{equation}\label{eq:esu-channel-twirl}
\mathbb E_{Q\sim\nu}[QP_rQ^\dagger]
=\delta_{rs}P_s,\qquad r\in\mathcal S.
\end{equation}
Choose a Hermitian Pauli $R$ such that $\{R,P_s\}=0$. For each
frequency candidate $k\in\{0,\ldots,K-1\}$, let
$s_k(t)\in\{\pm1\}$ be a prescribed piecewise-constant function
(e.g., $s_k(t)=\operatorname{sgn}[\cos(\omega_k t)]$), and let
$b_k(t)\in\{0,1\}$ satisfy $s_k(t)=(-1)^{b_k(t)}$.
On the joint frequency--system Hilbert space define
\begin{align}
D(t)\coloneqq\sum_{k=0}^{K-1}|k\rangle\langle k|
                      \otimes R^{b_k(t)},\qquad
A_Q(t)\coloneqq (I_K\otimes Q)D(t)
             (I_K\otimes H(t))D(t)^\dagger
             (I_K\otimes Q^\dagger).
\end{align}
Partition $[0,T]$ as $0=t_0<t_1<\cdots<t_L=T$, with
$\Delta_\ell=t_\ell-t_{\ell-1}$ and
$\tau\coloneqq\max_\ell\Delta_\ell$. Independently sample
$Q_\ell\sim\nu$ for each interval, but use the {same}
$Q_\ell$ in every frequency branch. Let
\begin{equation}
V_\ell(Q_\ell)\coloneqq\mathcal T
\exp\!\left[-i\int_{t_{\ell-1}}^{t_\ell} A_{Q_\ell}(u)\,du\right],
\end{equation}
and set
\begin{equation}
\widetilde U_{\mathbf Q}\coloneqq
V_L(Q_L)\cdots V_1(Q_1),\qquad
\mathcal C_L\coloneqq\mathbb E_{\mathbf Q}
\bigl[\operatorname{Ad}_{\widetilde U_{\mathbf Q}}\bigr],
\end{equation}
where $\operatorname{Ad}_U(X)=UXU^\dagger$. Let
\begin{align}
A_k\coloneqq\int_0^T s_k(t)\mu_s(t)\,dt,\qquad
U_{\rm ESU}\coloneqq\sum_{k=0}^{K-1}|k\rangle\langle k|
                        \otimes e^{-\rmi A_kP_s}.
\end{align}
Then we have the following theorem.
\begin{theorem}[Coherent ESU in the quantum-channel model]
\label{thm:randomized-esu-channel}
The ensemble-averaged, frequency-coherent channel obeys
\begin{equation}\label{eq:randomized-esu-diamond}\displaystyle
\|\mathcal C_L-\operatorname{Ad}_{U_{\rm ESU}}\|_\diamond
\le 4\Gamma^2\sum_{\ell=1}^{L}\Delta_\ell^2
\le 4\Gamma^2T\tau.
\end{equation}
In particular, for equal intervals $\Delta_\ell=T/L$,
\begin{equation}
\|\mathcal C_L-\operatorname{Ad}_{U_{\rm ESU}}\|_\diamond
\le\frac{4\Gamma^2T^2}{L}.
\end{equation}
The bound is uniform in the number $K$ of frequency candidates and
does not require a bound on $\|\dot H(t)\|$.
\end{theorem}

\begin{proof}
Because $D(t)$ and $I_K\otimes Q$ are unitary,
$\|A_Q(t)\|\le \Gamma$. Using that conjugation of any Pauli string
by $R^{b_k(t)}$ changes only its sign, the twirling condition
\eqref{eq:esu-channel-twirl} implies, pointwise in time,
\begin{equation}\label{eq:esu-channel-meanH}
\begin{aligned}
\overline A(t)
\coloneqq
\mathbb E_{Q\sim \nu}\left[A_Q(t)\right] =
\sum_{k=0}^{K-1}|k\rangle\langle k|
\otimes s_k(t)\mu_s(t)P_s.
\end{aligned}
\end{equation}
Consequently, $\|\overline A(t)\|\le \Gamma$ and
$[\overline A(t),\overline A(u)]=0$. The evolution of
$\overline A(t)$ is therefore exactly $U_{\rm ESU}$.

For a Hermitian operator $A$ on the joint register, introduce the
Liouvillian $\mathscr L_A(X)=-i[A,X]$. It satisfies
\begin{equation}\label{eq:esu-channel-liouvillian}
\|\mathscr L_A\|_\diamond\le 2\|A\|.
\end{equation}
Consider one interval $I_\ell=[a,b]$ of length $\Delta_\ell$.
Writing $\mathcal V_{\ell,Q}=\operatorname{Ad}_{V_\ell(Q)}$,
the integral equation for the propagator, iterated once, gives
\begin{align}
\mathcal V_{\ell,Q}
&=
\mathrm{id}
+\int_a^b\mathscr L_{A_Q(u)}\,du
+\mathcal E_{\ell,Q}, \\
\mathcal E_{\ell,Q}
&=
\int_a^b du\int_a^u dv\,
\mathscr L_{A_Q(u)}\mathscr L_{A_Q(v)}
\mathcal V_Q(v,a),
\end{align}
where $\mathcal V_Q(v,a)$ is the intermediate unitary channel.
Since $\|\mathcal V_Q(v,a)\|_\diamond=1$,
Eq.~\eqref{eq:esu-channel-liouvillian} yields
\begin{equation}\label{eq:esu-channel-remainder}
\|\mathcal E_{\ell,Q}\|_\diamond
\le
\int_a^b du\int_a^u dv\,(2\Gamma)^2
=
2\Gamma^2\Delta_\ell^2.
\end{equation}
The ideal interval channel
$\overline{\mathcal V}_\ell
=\operatorname{Ad}_{\mathcal T\exp[-i\int_a^b\overline A(u)\,du]}$
has the analogous expansion and the same remainder bound.
By linearity of $\mathscr L_A$ and
Eq.~\eqref{eq:esu-channel-meanH},
\begin{equation}
\mathbb E_Q\left[\mathscr L_{A_Q(u)}\right]
=
\mathscr L_{\overline A(u)}.
\end{equation}
Thus the first-order terms cancel in the difference of the
averaged actual and ideal interval channels, giving
\begin{equation}\label{eq:esu-channel-local}
\left\|
\mathbb E_Q[\mathcal V_{\ell,Q}]
-\overline{\mathcal V}_\ell
\right\|_\diamond
\le
4\Gamma^2\Delta_\ell^2.
\end{equation}
Independence of the random frames across time intervals implies
\begin{equation}
\mathcal C_L
=\bigl(\mathbb E_{Q_L}\mathcal V_{L,Q_L}\bigr)
\circ\cdots\circ
\bigl(\mathbb E_{Q_1}\mathcal V_{1,Q_1}\bigr).
\end{equation}
Likewise,
$\operatorname{Ad}_{U_{\rm ESU}}
=\overline{\mathcal V}_L\circ\cdots\circ
 \overline{\mathcal V}_1$.
A telescoping expansion, the triangle inequality, and the fact
that every channel has diamond norm one imply
\begin{equation}
\|\mathcal C_L-\operatorname{Ad}_{U_{\rm ESU}}\|_\diamond
\le\sum_{\ell=1}^L
\left\|\mathbb E_Q\mathcal V_{\ell,Q}
-\overline{\mathcal V}_\ell\right\|_\diamond.
\end{equation}
Using Eq.~\eqref{eq:esu-channel-local} and
$\sum_\ell\Delta_\ell^2\le T\tau$ proves
Eq.~\eqref{eq:randomized-esu-diamond}.
Crucially, the argument was performed on the {joint}
frequency--system Hilbert space; hence the diamond bound controls
off-diagonal coherences $|k\rangle\langle k'|$ as well as the
diagonal frequency branches.
\end{proof}

An immediate corollary is the following.
\begin{corollary}
\label{cor:randomized-esu-channel-search}
Under the hypotheses of \thref{thm:randomized-esu-channel}, let
$\mathcal C_L^{(-1)}\coloneqq \operatorname{Ad}_{I_K\otimes R}\circ\mathcal C_L\circ \operatorname{Ad}_{I_K\otimes R}$.
Writing $\epsilon_{\rm ESU}\coloneqq4\Gamma^2T\tau$, one has
\begin{equation}
\bigl\|\mathcal C_L^{(-1)}
-\operatorname{Ad}_{U_{\rm ESU}^\dagger}\bigr\|_\diamond
\le\epsilon_{\rm ESU}.
\end{equation}
Moreover, consider any fixed (or capped adaptive) QSP--BBHT circuit
using at most $q$ ideal calls to $U_{\rm ESU}$ or
$U_{\rm ESU}^\dagger$. If each physical oracle call is made with
{fresh independent} reshaping randomness, then the averaged
implemented circuit channel $\widetilde{\mathcal A}$ and its ideal
counterpart $\mathcal A$ satisfy
\begin{equation}\label{eq:esu-channel-circuit}
\|\widetilde{\mathcal A}-\mathcal A\|_\diamond
\le q\epsilon_{\rm ESU}.
\end{equation}
Consequently, the difference in probabilities of any output event
is at most $q\epsilon_{\rm ESU}/2$.
\end{corollary}

\begin{proof}
Since $RP_sR=-P_s$, one has
$(I_K\otimes R)U_{\rm ESU}(I_K\otimes R)=U_{\rm ESU}^\dagger$.
Unitary invariance of the diamond norm gives the first bound.
Independent resampling across oracle invocations ensures that
the averaged circuit is the composition of the averaged oracle
channels with the intervening exact controls. Telescoping the
$q$ oracle replacements establishes
Eq.~\eqref{eq:esu-channel-circuit}. The probability statement follows
from the operational characterization of trace distance.
\end{proof}

If $\mu_s(t)=B_s+C_s\cos(\omega_st)$, a known
frequency-controlled rotation
\begin{gather}
D_B=\sum_k|k\rangle\langle k|
\otimes \exp\left(\rmi \widehat B_s \int_0^T s_k(t)\,dtP_s\right),
\end{gather}
changes the ideal phase to
$\int_0^T s_k(t)[(B_s-\widehat B_s)+C_s\cos(\omega_st)]dt$.
Composing both the ideal and the averaged actual channel with
$\operatorname{Ad}_{D_B}$ leaves the diamond error unchanged.

The theorem does not imply that a particular sampled
$\widetilde U_{\mathbf Q}$ is $O(L^{-1})$-close to the ideal unitary.
Nor may the single-query averaged bound simply be used $q$ times
when the same random schedule is reused throughout the search:
that case contains correlations between oracle errors. Independent
resampling at each oracle call permits the channel-level hybrid bound.
The sensing-time cost of one oracle call is $T$, whereas its control
cost is $L$ reshaping segments plus the controlled ESU pulses. To make
the additional event-probability error at most $\delta_{\rm impl}$
for $q$ oracle calls, a sufficient choice is
$L\ge 2q\Gamma^2T^2/\delta_{\rm impl}$ for equal-duration intervals,
using the event-probability bound above (a stronger
$L\ge4q\Gamma^2T^2/\delta_{\rm impl}$ ensures diamond distance
at most $\delta_{\rm impl}$). Thus channel-level correctness does
not by itself establish a quadratic improvement in the number of
control operations.

The sensing-time cost of one ESU query is $T$,
whereas its control cost includes $L$
reshaping segments and frequency-controlled
modulation pulses.

For a QSP--BBHT circuit using at most $q$
ESU queries, fresh independent reshaping
schedules give an accumulated diamond-norm
error bounded by
\begin{equation}
\epsilon_{\rm total}
\le \frac{4q\Gamma^2T^2}{L}.
\end{equation}
To make the additional output-event error
at most $\delta_{\rm impl}$, it suffices
to choose
\begin{equation}
L\ge
\frac{2q\Gamma^2T^2}{\delta_{\rm impl}}.
\end{equation}
The corresponding number of reshaping
segments therefore admits the sufficient
resource bound
\begin{equation}
N_{\rm resh}
=
O\left(
\frac{q^2\Gamma^2T^2}{\delta_{\rm impl}}
\right).
\end{equation}

Thus, the quadratic improvement in
frequency-search queries does not
necessarily translate into a quadratic
improvement in elementary control
operations. The latter also depends on
the implementation of the controlled
modulation pulses and signal attenuation.
A complete optimization of these control
resources is beyond the scope of this work.

\section{Quantum frequency search}
\label{proof:frequency_search}

We establish the frequency-search guarantee of
Theorem~\ref{thm:frequency_search}. We first analyze attenuation
and frequency discrimination, then construct the QSP--BBHT search.

\subsection{Signal attenuation}

After static compensation, the isolated Hamiltonian is
\begin{equation}
    H_{\rm res}(t)=[\delta B+C\cos(\omega t)]P,
    \qquad \delta B=B-\widehat B,
    \label{eq:H-res}
\end{equation}
where the preliminary estimates give
\begin{equation}
    0<C_-\le |C|\le C_+<2C_-.
    \label{eq:amplitude-interval}
\end{equation}

\begin{lemma}[Signal attenuation]
\label{lem:amplitude_attenuation}
Let $H_{\rm iso}(t)=h(t)P$, where $h$ is real and continuously
differentiable and $P$ is a nonidentity Hermitian Pauli operator.
For any $\lambda\in(0,1]$, the evolution $U_{\rm eff}(T)$ generated
by $\lambda h(t)P$ can be approximated using $m$ equal control
cycles of instantaneous Pauli pulses, with
\begin{equation}
    \|U_m(T)-U_{\rm eff}(T)\|
    \le \frac{(1-\lambda^2)L_hT^2}{4m},
    \qquad L_h=\sup_{t\in[0,T]}|h'(t)|.
    \label{eq:attenuation_error}
\end{equation}
\end{lemma}

\begin{proof}
Choose a Hermitian Pauli operator $R$ satisfying $RPR=-P$.
On each interval $I_l=[a_l,a_l+\Delta]$, with $\Delta=T/m$,
use two $R$ pulses to realize the toggling sign $f(t)$, equal to
$+1$ for the first $(1+\lambda)\Delta/2$ and $-1$ for the remainder.
The final pulse restores the original Pauli frame.
For $\lambda=1$, no pulses are needed.
Since all toggling-frame Hamiltonians commute,
\begin{equation}
    U_m(T)=e^{-\rmi P\int_0^T f(t)h(t)\,dt},
    \qquad
    U_{\rm eff}(T)=e^{-\rmi\lambda P\int_0^T h(t)\,dt}.
\end{equation}
Define $F_l(u)=\int_{a_l}^{u}[f(t)-\lambda]dt$.
This nonnegative triangular function vanishes at both endpoints
and has integral $(1-\lambda^2)\Delta^2/4$. Integration by parts gives
\begin{equation}
    \left|\int_{I_l}[f(t)-\lambda]h(t)\,dt\right|
    \le L_h\int_{I_l}F_l(t)\,dt
    =\frac{(1-\lambda^2)L_h\Delta^2}{4}.
\end{equation}
Summing over the cycles and using
$\|e^{-\rmi aP}-e^{-\rmi bP}\|\le|a-b|$ proves the claim.
\end{proof}

In the ideal attenuation limit, write
\begin{equation}
    H_{\rm mod}(t)=[\epsilon_b+c\cos(\omega t)]P,
    \qquad \epsilon_b=\lambda\delta B,\quad c=\lambda C.
    \label{eq:modulated-hamiltonian}
\end{equation}
Defining $\epsilon_\omega^\pm=\lambda C_\pm$, we have
\begin{equation}
    0<\epsilon_\omega^-\le |c|\le\epsilon_\omega^+
    <2\epsilon_\omega^-.
    \label{eq:attenuated-amplitude-range}
\end{equation}
The same attenuation lemma applies before static compensation,
with $h(t)=B+C\cos(\omega t)$.

\subsection{Frequency discrimination}
\label{app:parameters}

Choose the interrogation time
\begin{equation}
    T_\omega=\frac{\pi^2}{4\epsilon_\omega^+}.
    \label{eq:ESU-interrogation-time}
\end{equation}
For candidate $\omega_k$, the ESU uses
$s_k(t)=\sgn[\cos(\omega_k t)]$ and accumulates the phase
\begin{equation}
    A_k=\int_0^{T_\omega}s_k(t)
    [\epsilon_b+c\cos(\omega t)]\,dt.
    \label{eq:frequency_phase}
\end{equation}
The required discrimination promises are
\begin{align}
    |\omega-\omega_k|T_\omega\le r_{\rm in}
    &\Longrightarrow |A_k|\ge a_{\rm in},
    \label{eq:promise-in}\\
    |\omega-\omega_k|T_\omega\ge r_{\rm out}
    &\Longrightarrow |A_k|\le a_{\rm out},
    \label{eq:promise-out}
\end{align}
where $0<r_{\rm in}<r_{\rm out}$ and
$0<a_{\rm out}<a_{\rm in}\le\pi/2$. We also require
\begin{equation}
    |A_k|\le\pi-a_{\rm in}
    \quad\text{for all }k.
    \label{eq:qsp-phase-range}
\end{equation}

\begin{lemma}[Frequency discrimination]
\label{lem:frequency-discrimination}
Assume Eq.~\eqref{eq:attenuated-amplitude-range},
$|\epsilon_b|\le B_+$, and
$0<\omega_{\min}\le\omega,\omega_k\le\omega_{\max}$.
Suppose $\omega_{\max}\le(3-\gamma)\omega_{\min}$ for
$\gamma\in(0,2)$, and
\begin{equation}
    \epsilon_{\rm corr}
    =\frac{\pi}{2\omega_{\min}T_\omega}
      \left(1+\frac{1}{3\gamma}\right)
      +\frac{\pi B_+}{2\omega_{\min}}\le0.05.
\end{equation}
Then Eqs.~\eqref{eq:promise-in}--\eqref{eq:qsp-phase-range}
hold with
\begin{equation}
    r_{\rm in}=\frac12,\qquad r_{\rm out}=\pi,
    \qquad a_{\rm in}=0.70,\qquad a_{\rm out}=0.40.
\end{equation}
\end{lemma}

\begin{proof}
Write $T=T_\omega$ and $d_k=(\omega-\omega_k)T$.
Decompose $A_k=A_C(k,T)+A_B(k,T)$ into its oscillatory and
static contributions. The Fourier expansion
\begin{equation}
    \sgn(\cos x)=\frac4\pi\sum_{m=0}^{\infty}
    \frac{(-1)^m}{2m+1}\cos[(2m+1)x]
    \label{eq:square-wave-Fourier}
\end{equation}
converges in $L^2$ over a period and may be integrated against
$\cos(\omega t)$ on any finite interval. Thus,
\begin{align}
    A_C(k,T)
    &=\frac{2cT}{\pi}\sum_{m=0}^{\infty}
    \frac{(-1)^m}{2m+1}
    \big[\sinc((\omega-(2m+1)\omega_k)T)\notag\\
    &\hspace{35mm}+\sinc((\omega+(2m+1)\omega_k)T)\big],
    \label{eq:A-Fourier}
\end{align}
where $\sinc x=\sin x/x$ with $\sinc 0=1$. Separating the
resonant term gives
\begin{equation}
    A_C(k,T)=\alpha\sinc(d_k)+R_k,
    \qquad \alpha=\frac{2cT}{\pi}.
    \label{eq:A-main-remainder}
\end{equation}
By the amplitude bounds and the choice of $T$,
\begin{equation}
    \frac{\pi}{4}<|\alpha|\le\frac{\pi}{2}.
    \label{eq:alpha-range}
\end{equation}
The fundamental counter-rotating term satisfies
\begin{equation}
    |\sinc((\omega+\omega_k)T)|
    \le\frac{1}{2\omega_{\min}T}.
    \label{eq:fund-counter-bound}
\end{equation}
For $m\ge1$, the band restriction implies
\begin{equation}
    (2m+1)\omega_k-\omega
    \ge(2m-2+\gamma)\omega_{\min}.
    \label{eq:higher-harmonic-gap}
\end{equation}
The $m=1$ difference-frequency term (including its Fourier
weight) is therefore bounded by $1/(3\gamma\omega_{\min}T)$.
Using $|\sinc x|\le1/|x|$, the remaining weighted contributions
are bounded by
\begin{align}
    \sum_{m=2}^{\infty}
    \frac{1}{(2m+1)(2m-2+\gamma)\omega_{\min}T}
    &\le\frac{1}{4\omega_{\min}T},
    \label{eq:higher-difference-bound}\\
    \sum_{m=1}^{\infty}
    \frac{1}{(2m+1)(2m+2)\omega_{\min}T}
    &\le\frac{1}{4\omega_{\min}T},
    \label{eq:higher-sum-bound}
\end{align}
where we used the telescoping sums of $1/[4m(m-1)]$ and
$1/[4m(m+1)]$, respectively. Consequently,
\begin{equation}
    |R_k|\le\frac{\pi}{2\omega_{\min}T}
    \left(1+\frac{1}{3\gamma}\right).
    \label{eq:R-bound}
\end{equation}
The primitive of $\sgn(\cos x)$ is a triangular wave with
absolute value at most $\pi/2$, so
\begin{equation}
    |A_B(k,T)|=\left|\epsilon_b\int_0^T s_k(t)dt\right|
    \le\frac{\pi B_+}{2\omega_{\min}}.
    \label{eq:B-bound}
\end{equation}
Combining the two contributions gives
\begin{equation}
    A_k=\alpha\sinc(d_k)+E_k,
    \qquad |E_k|\le\epsilon_{\rm corr}.
    \label{eq:effective-sinc-response}
\end{equation}
For $|d_k|\le1/2$, monotonicity of the main sinc lobe yields
\begin{equation}
    |A_k|\ge\frac{\pi}{4}\sinc(1/2)-0.05
    >0.70.
\end{equation}
For $|d_k|\ge\pi$, the largest sidelobe magnitude is
$\rho_1=|\sinc x_1|\approx0.217234$, where $x_1\approx4.493409$
is the first positive nonzero solution of $\tan x_1=x_1$.
Hence
\begin{equation}
    |A_k|\le\frac{\pi}{2}\rho_1+0.05<0.40.
\end{equation}
Finally,
\begin{equation}
    |A_k|\le\frac{\pi}{2}+0.05<\pi-a_{\rm in},
    \label{eq:frequency-phase-range}
\end{equation}
which proves all three promises.
\end{proof}

\subsection{Quantum signal processing filter}

Let $W=\omega_{\max}-\omega_{\min}>0$. Choose the midpoint grid
\begin{equation}
    K=\max\left\{1,\left\lceil\frac{WT_\omega}{2r_{\rm in}}\right\rceil\right\},
    \quad \Delta\omega=\frac WK,
    \quad \omega_k=\omega_{\min}+(k+\tfrac12)\Delta\omega,
    \label{eq:grid}
\end{equation}
for $k=0,\ldots,K-1$. Define the sets
\begin{align}
    \mathcal M_{\rm in}&=\{k:|d_k|\le r_{\rm in}\},\\
    \mathcal M_{\rm gap}&=\{k:r_{\rm in}<|d_k|<r_{\rm out}\},\\
    \mathcal M_{\rm out}&=\{k:|d_k|\ge r_{\rm out}\},
\end{align}
where $d_k=(\omega-\omega_k)T_\omega$. The midpoint grid ensures
$\mathcal M_{\rm in}\ne\varnothing$, and for fixed thresholds,
\begin{equation}
    |\mathcal M_{\rm in}\cup\mathcal M_{\rm gap}|=O(1).
    \label{eq:number-near-candidates}
\end{equation}
Assume coherent access to the ESU and its inverse:
\begin{equation}
    U_{\rm ESU}=\sum_{k=0}^{K-1}|k\rangle\langle k|
    \otimes e^{\rmi A_k Z}.
    \label{eq:ESU_oracle}
\end{equation}
Set $x_k=\cos A_k$. The promises imply
$|x_k|\le\cos a_{\rm in}$ for inner candidates and
$|x_k|\ge\cos a_{\rm out}$ for outer candidates, giving the gap
\begin{equation}
    \Delta_{\rm QSP}=\cos a_{\rm out}-\cos a_{\rm in}>0.
    \label{eq:qsp-gap}
\end{equation}

We construct a QSP filter with success flag $|1\rangle$:
\begin{equation}
    U_{\rm QSP}|k\rangle|0\rangle
    =|k\rangle(F_k|0\rangle+G_k|1\rangle),
    \qquad |F_k|^2+|G_k|^2=1,
    \label{eq:qsp-frequency-filter}
\end{equation}
satisfying
\begin{align}
    |G_k|^2&\ge1-\varepsilon_{\rm filt},\quad k\in\mathcal M_{\rm in},\notag\\
    |G_k|^2&\le\varepsilon_{\rm filt},\quad k\in\mathcal M_{\rm out}.
    \label{eq:filter}
\end{align}
No constraint is imposed in the gap region.

To establish realizability, set $u=\cos^2 a_{\rm in}$,
$v=\cos^2 a_{\rm out}$ and $g=v-u>0$. Choose an odd degree $d$
and an odd integer $\ell\in[1,d]$ such that
$\ell/d\in[u+g/4,v-g/4]$. Define the polynomial
\begin{equation}
    b(y)=\sum_{j=\ell}^{d}\binom{d}{j}y^j(1-y)^{d-j}.
\end{equation}
For $y\in[0,1]$, this is a binomial tail probability. Hoeffding's
inequality gives $b(y)\le\varepsilon_{\rm filt}$ for $y\le u$
and $b(y)\ge1-\varepsilon_{\rm filt}$ for $y\ge v$, provided
$d=O(g^{-2}\log(1/\varepsilon_{\rm filt}))$ is chosen sufficiently
large (with $\varepsilon_{\rm filt}\le1/2$).

Moreover, $b(0)=0$, $b(1)=1$, and
\begin{equation}
    b'(y)=d\binom{d-1}{\ell-1}y^{\ell-1}(1-y)^{d-\ell}\ge0
    \qquad (y\in\mathbb R),
\end{equation}
since both exponents are even. Therefore $b(y)/y$ and
$[1-b(y)]/(1-y)$ are nonnegative real polynomials on $\mathbb R$
(with the removable values at the endpoints understood).
By polynomial factorization, there exist complex polynomials
$p,q$ of degree at most $(d-1)/2$ such that, for real $y$,
\begin{equation}
    |p(y)|^2=\frac{b(y)}{y},\qquad
    |q(y)|^2=\frac{1-b(y)}{1-y}.
\end{equation}
The polynomials $P_d(x)=xp(x^2)$ and $Q_d(x)=q(x^2)$ have the
required odd and even parities, respectively, and satisfy
\begin{equation}
    |P_d(x)|^2+(1-x^2)|Q_d(x)|^2=1.
\end{equation}
The standard QSP characterization~\cite{Martyn2021} then gives a
sequence of degree $d$ for signal rotation $e^{\rmi A_k X}$,
obtained from the ESU by Hadamard conjugation. Its success
probability is $|G_k|^2=1-b(x_k^2)$, proving Eq.~\eqref{eq:filter}.
The number of ESU queries per filter application is
\begin{equation}
    d_{\rm QSP}=O\left(g^{-2}\log\frac1{\varepsilon_{\rm filt}}\right).
    \label{eq:qsp-degree-frequency}
\end{equation}
For the fixed thresholds of Lemma~\ref{lem:frequency-discrimination},
$g$ is a positive constant.

\subsection{Frequency search by amplitude amplification}

Let $W_K|0\rangle=K^{-1/2}\sum_{k=0}^{K-1}|k\rangle$ and define
$O_B=U_{\rm QSP}(W_K\otimes I)$ and
$\Pi=I_K\otimes|1\rangle\langle1|$. The initial success probability is
\begin{equation}
    p_{\rm good}=\frac1K\sum_k|G_k|^2
    \ge\frac{1-\varepsilon_{\rm filt}}{K}.
    \label{eq:BBHT-good-probability}
\end{equation}
We use randomized amplitude amplification with Grover iterate
$G=-O_B(I-2|0,0\rangle\langle0,0|)O_B^\dagger(I-2\Pi)$.

\begin{theorem}[Quantum frequency search]
\label{thm:frequency-search-formal}
Under the above amplitude and discrimination promises, assume
coherent access to $U_{\rm ESU}$ and its inverse. For
$\delta\in(0,1)$, the capped BBHT-type procedure returns an
estimate satisfying
\begin{equation}
    |\widehat\omega-\omega|<\frac{r_{\rm out}}{T_\omega}
    =O(\epsilon_\omega^+)
    \label{eq:frequency-search-accuracy}
\end{equation}
with probability at least $1-\delta$. Its expected query count is
\begin{equation}
    \mathbb E[N_U]=O\left(\frac{\sqrt K}{g^2}
    \log\frac{4K}\delta\right),
    \label{eq:frequency-query-complexity}
\end{equation}
and its maximum query count is bounded by
\begin{equation}
    q_{\max}=O\left(\frac{\sqrt K}{g^2}
    \log\frac{4K}\delta\log\frac2\delta\right).
\end{equation}
The expected total sensing time satisfies
\begin{equation}
    \mathbb E[T_{\rm tot}]=T_\omega\mathbb E[N_U].
    \label{eq:frequency-sensing-time}
\end{equation}
\end{theorem}

\begin{proof}
Choose $\varepsilon_{\rm filt}=\delta/(4K)$, so
$p_{\rm good}\ge3/(4K)$. Let $p=p_{\rm good}$ and
$\theta=\arcsin\sqrt p$. A trial first prepares $O_B|0,0\rangle$
and measures $\Pi$. If unsuccessful, it prepares the state anew,
chooses $j$ uniformly from $\{0,\ldots,M-1\}$ with
$M=\lceil2\sqrt K\rceil$, applies $G^j$, and measures $\Pi$.
For $p>1/2$, the initial measurement succeeds with probability
at least $1/2$. For $p\le1/2$, the randomized amplification
succeeds with average probability~\cite{Boyer1998}
\begin{equation}
    \frac12-\frac{\sin(4M\theta)}{4M\sin(2\theta)}.
\end{equation}
Since $\sin(2\theta)\ge\sqrt{2p}\ge\sqrt{3/(2K)}$,
this probability is at least $1/4$. Thus each trial succeeds
with probability at least $1/4$ and costs $O(M)$ applications of
$O_B$ or $O_B^\dagger$. Stop upon success or after
$R=\lceil\log(2/\delta)/\log(4/3)\rceil$ trials. The probability
of no successful flag is at most $(3/4)^R\le\delta/2$,
and the expected number of trials is at most four.

Amplitude amplification preserves the relative amplitudes in the
successful subspace. Hence, conditional on a successful flag,
\begin{equation}
    \Pr(k\in\mathcal M_{\rm out}\mid\text{success})
    =\frac{\sum_{k\in\mathcal M_{\rm out}}|G_k|^2}
           {\sum_k|G_k|^2}
    \le\frac{K\varepsilon_{\rm filt}}{1-\varepsilon_{\rm filt}}
    <\frac\delta2.
\end{equation}
Every nonouter candidate satisfies Eq.~\eqref{eq:frequency-search-accuracy}.
The total failure probability is therefore at most $\delta$.
Each trial costs $O(\sqrt K d_{\rm QSP})$ ESU queries.
The expected query bound follows from the constant expected number
of trials, and the maximum query bound follows from the cap $R$.
\end{proof}

For fixed discrimination thresholds and $W=\Omega(\epsilon_\omega^+)$,
we have $K=\Theta(WT_\omega)$. Thus
\begin{equation}
    \mathbb E[T_{\rm tot}]
    =\widetilde O\left(\frac{\sqrt W}{(\epsilon_\omega^+)^{3/2}}\right).
\end{equation}
For a target frequency accuracy $\epsilon_{\rm tar}$, choosing
$\epsilon_\omega^+=\Theta(\epsilon_{\rm tar})$ whenever attainable
by attenuation and consistent with the discrimination conditions gives
\begin{equation}
    \mathbb E[T_{\rm tot}]
    =\widetilde O\left(\frac{\sqrt W}{\epsilon_{\rm tar}^{3/2}}\right).
    \label{eq:frequency-final-complexity}
\end{equation}

To apply attenuation and sign modulation jointly, refine the control
partition at every switching time of every $s_k$. On each resulting
interval $I_l$ of length $\Delta_l$, apply the duty cycle in
Lemma~\ref{lem:amplitude_attenuation}. Because each $s_k$ is constant
on $I_l$, the same bound applies to the attenuated phase in every
branch. The resulting joint unitary error is bounded by
$(1-\lambda^2)L_h\sum_l\Delta_l^2/4$, independently of $K$. The controlled Pauli frame changes are
implemented as exact controlled Pauli gates (or with their branch
phases corrected).
Together with coherent reshaping, analyzed in
Appendix~\ref{app:coherent-esu}, this permits a uniform per-query
channel error bound $\epsilon_{\rm ESU}$, including attenuation.
For a prescribed total failure probability $\delta$, run the ideal
search with budget $\delta/2$ and choose the per-query error so that
$q_{\max}\epsilon_{\rm ESU}\le\delta$ (with fresh independent
reshaping randomness). The channel hybrid bound then contributes
at most $\delta/2$ to the output-event error. This establishes
correctness under finite implementation errors without including
the control overhead in the sensing-time complexity. The bounded
query count also controls the change in its expectation: the total
variation bound gives an additional contribution at most
$\delta q_{\max}/2$, which has the same asymptotic order or smaller
than the ideal expected query count.

\section{Refinement estimation of \texorpdfstring{$B_s$}{Bs} and \texorpdfstring{$C_s$}{Cs}}
\label{app:refinement}

We establish the refinement guarantees of
Theorem~\ref{thm:amplitude-refinement}. Throughout,
we consider a target Pauli term isolated by Hamiltonian
reshaping, with scalar coefficient
\begin{equation}
    h_s(t)=B_s+C_s\cos(\omega_st).
\end{equation}

\subsection{Refinement with known frequency}

If $\omega_s$ is known exactly, choose interrogation times
$t_m=2\pi m/\omega_s$, with $m\in\mathbb N$ positive.
The unmodulated evolution and the evolution under
sign modulation $y_s(t)=\operatorname{sgn}[\cos(\omega_st)]$
are, respectively,
\begin{align}
    U_s^{(B)}(t_m)=e^{-\rmi B_st_mP_s},\qquad
    U_s^{(C)}(t_m)=e^{-\rmi(2C_s/\pi)t_mP_s}.
\end{align}
The second identity follows from
\begin{equation}
    \int_0^{t_m}y_s(t)\,dt=0,\qquad
    \frac{1}{t_m}\int_0^{t_m}y_s(t)\cos(\omega_st)\,dt
    =\frac{2}{\pi}.
\end{equation}
The corresponding ideal Ramsey signals are
\begin{align}
    Z_s^{(B)}(t_m)=e^{\rmi 2B_st_m},\qquad 
    Z_s^{(C)}(t_m)=e^{\rmi(4C_s/\pi)t_m}.
\end{align}
Both coefficients can therefore be refined by robust
phase estimation~\cite{kimmel15robust}, using the
preliminary estimates to resolve the initial phase ambiguity.

\subsection{Frequency-mismatch bias}

In practice, the control is synchronized with the estimated
frequency $\widehat\omega_s>0$. Let
$\delta\omega_s=\widehat\omega_s-\omega_s$, where $\omega_s>0$,
and choose
\begin{equation}
    t_m=\frac{2\pi m}{\widehat\omega_s},\qquad
    \widehat y_s(t)=\operatorname{sgn}[\cos(\widehat\omega_st)].
\end{equation}
Under ideal reshaping, control, and phase readout,
the inferred coefficients are
\begin{align}
    B_s^{(m)}&=\frac{1}{t_m}\int_0^{t_m}h_s(t)\,dt,\\
    C_s^{(m)}&=\frac{\pi}{2t_m}
    \int_0^{t_m}\widehat y_s(t)h_s(t)\,dt.
\end{align}

\begin{lemma}[Frequency-mismatch bias]
\label{lem:frequency_mismatch_bias}
Under the above conditions,
\begin{align}
    |B_s^{(m)}-B_s|
    &\le \frac{|C_s|}{\omega_s}|\delta\omega_s|,
    \label{eq:B_frequency_error}\\
    |C_s^{(m)}-C_s|
    &\le \left(\frac{\pi}{2}-1\right)
    \frac{|C_s|}{\widehat\omega_s}|\delta\omega_s|
    +\frac{\pi|C_s|}{12}(\delta\omega_st_m)^2.
    \label{eq:C_frequency_error}
\end{align}
\end{lemma}

\begin{proof}
Since $\omega_st_m=2\pi m-\delta\omega_st_m$,
direct integration gives
\begin{equation}
    B_s^{(m)}-B_s
    =-\frac{C_s}{\omega_st_m}\sin(\delta\omega_st_m).
\end{equation}
Equation~\eqref{eq:B_frequency_error} follows from
$|\sin x|\le |x|$.

For amplitude refinement, the static contribution cancels
exactly because $\int_0^{t_m}\widehat y_s(t)\,dt=0$.
Writing $r=\omega_s/\widehat\omega_s$, we obtain
\begin{equation}
    C_s^{(m)}=\frac{\pi C_s}{2}\kappa_s(r),\qquad
    \kappa_s(r)=\frac{1}{2\pi m}\int_0^{2\pi m}
    \operatorname{sgn}(\cos x)\cos(rx)\,dx.
\end{equation}
Direct integration gives $\kappa_s(1)=2/\pi$.
Using $\frac{d}{dx}|\cos x|=-\operatorname{sgn}(\cos x)\sin x$
almost everywhere and integrating by parts yields
\begin{align}
    \kappa_s'(1)
    &=\frac{1}{2\pi m}\int_0^{2\pi m}
        x\frac{d}{dx}|\cos x|\,dx =1-\frac{2}{\pi}.
\end{align}
Moreover,
\begin{equation}
    |\kappa_s''(r)|
    \le\frac{1}{2\pi m}\int_0^{2\pi m}x^2\,dx
    =\frac{(2\pi m)^2}{3}.
\end{equation}
Since $r-1=-\delta\omega_s/\widehat\omega_s$,
Taylor's theorem gives
\begin{equation}
    \left|\kappa_s(r)-\frac{2}{\pi}
    +\left(1-\frac{2}{\pi}\right)
    \frac{\delta\omega_s}{\widehat\omega_s}\right|
    \le\frac{(\delta\omega_st_m)^2}{6}.
\end{equation}
Multiplying by $\pi|C_s|/2$ and applying the triangle
inequality proves Eq.~\eqref{eq:C_frequency_error}.
\end{proof}

\subsection{Finite-shot refinement guarantee}

To incorporate frequency mismatch into phase unwrapping,
consider either coefficient $X=B_s$ or $X=C_s$, with
phase calibration factor $g_X=2$ or $g_X=4/\pi$,
respectively. Let $\beta_X(t)$ denote a known upper
bound on its frequency-induced coefficient bias, obtained
from Lemma~\ref{lem:frequency_mismatch_bias} using the
available parameter bounds and frequency-error guarantee.
Choose interrogation times $t_j=2^jt_0$, $j=0,\ldots,J$,
where $t_0$ is an integer multiple of $2\pi/\widehat\omega_s$,
and let $T_X=t_J$.

Condition on the validity of the preliminary coefficient
and frequency estimates. Suppose the preliminary estimate
$\widehat X_{\rm pre}$ satisfies
$|\widehat X_{\rm pre}-X|\le\epsilon_{X,0}$.
Assume that the measured Ramsey phases $\widehat\phi_j$
have simultaneous wrapped error at most $\epsilon_\phi$
relative to the actual ideal-control phases, with
probability at least $1-\delta_X$. This event can be
obtained using the quadrature concentration argument in
Appendix~\ref{app:short_time}, with reshaping and control
errors included in the phase-error budget.
The total wrapped phase error relative to $g_XXt_j$ is
then bounded by
\begin{equation}
    \operatorname{dist}_{2\pi}(\widehat\phi_j,g_XXt_j)
    \le \Delta_j
    \coloneqq\epsilon_\phi+g_Xt_j\beta_X(t_j).
\end{equation}
Let $\Delta=\max_j\Delta_j$. Assume
\begin{equation}
    g_Xt_0\epsilon_{X,0}+\Delta<\pi,
    \qquad 3\Delta<\pi.
    \label{eq:refinement-unwrap-condition}
\end{equation}

At each scale, select the candidate
$(\widehat\phi_j+2\pi\ell)/(g_Xt_j)$, $\ell\in\mathbb Z$,
closest to the estimate at the previous scale (or to
$\widehat X_{\rm pre}$ at $j=0$). On the simultaneous
phase-error event, a correct candidate lies within
$\Delta_j/(g_Xt_j)$ of $X$. The first condition in
Eq.~\eqref{eq:refinement-unwrap-condition} ensures correct
initialization. At subsequent scales, the distance from
the previous estimate to the correct candidate is at most
\begin{equation}
    \frac{\Delta_{j-1}}{g_Xt_{j-1}}+
    \frac{\Delta_j}{g_Xt_j}
    \le\frac{3\Delta}{g_Xt_j}<\frac{\pi}{g_Xt_j},
\end{equation}
which is less than half the branch spacing. Induction
therefore guarantees correct phase unwrapping at every
scale. In particular, the final estimate satisfies
\begin{equation}
    |\widehat X^{\rm ref}-X|
    \le\frac{\epsilon_\phi}{g_XT_X}+\beta_X(T_X)
\end{equation}
with conditional probability at least $1-\delta_X$.

The selected branch also obeys the tighter bound obtained
by replacing $\beta_X(T_X)$ with the actual coefficient bias.
Applying Lemma~\ref{lem:frequency_mismatch_bias}, with
fixed coefficient and frequency bounds, yields
\begin{align}
    |\widehat B_s^{\rm ref}-B_s|
    &=O\left(T_B^{-1}+|\delta\omega_s|\right),\\
    |\widehat C_s^{\rm ref}-C_s|
    &=O\left(T_C^{-1}+|\delta\omega_s|
              +(\delta\omega_sT_C)^2\right),
\end{align}
where the bias bounds used in the unwrapping procedure
may employ a certified upper bound on $|\delta\omega_s|$.
For sufficiently small constants, frequency accuracies
$O(T_B^{-1})$ and $O(T_C^{-3/2})$, respectively, keep the
frequency-induced phase errors within the unwrapping
tolerance and preserve inverse-time coefficient accuracy,
provided the initial branch condition also holds.
This establishes Theorem~\ref{thm:amplitude-refinement}.

\end{document}